\documentclass{aa}  

\usepackage{graphicx}
\usepackage{txfonts}
\usepackage{lipsum}
\usepackage{subcaption}         % necessary for continued figures, example in section 3
\usepackage{lscape}             % to rotate a single page table, example in appendix.
\usepackage{placeins}           % useful with \FloatBarrier, to keep 
\usepackage{enumitem}                                
\usepackage[colorlinks=true,
            linkcolor=blue,
            citecolor=blue,
            urlcolor=blue]{hyperref}
\begin{document}

%%%%%%%%%%%%%%%%%%%%%%%%%%%%%%%%%%%%%%%%
% if you use custom commands in your title,
% ensure to check your title when submitting!
%%%%%%%%%%%%%%%%%%%%%%%%%%%%%%%%%%%%%%%%
   \title{Wolf–Rayet stars and diffuse interstellar bands in nuclear star-forming rings: Resolving stellar metallicity and reddening anomalies in full spectral fitting}

   %\subtitle{Wolf-Rayet Stars and Diffuse Interstellar Bands}

%%%%%%%%%%%%%%%%%%%%%%%%%%%%%%%%%%%%%%%%
% Please separate each author with the \and command
%
% Use the \corrauth to provide the corresponding
% author address. It will be automatically inserted as 
% footnote in the PDF output.
%
% Please DO NOT include ORCIDs next to author names.
% Instead, please provide an active address for each coauthor:
% it will be automatically extracted by EDPS editorial system, 
% and co-authors will be be able to authenticate their ORCID.
%
% Only authenticated ORCIDs will be taken into account.
% ORCIDs included here will be removed.
%%%%%%%%%%%%%%%%%%%%%%%%%%%%%%%%%%%%%%%%

   \author{A. Boecker\inst{1}\email{alina.boecker@univie.ac.at} 
        \and J. Falc\'on-Barroso\inst{2,3}\email{jesus.falcon.barroso@iac.es}
        \and M. Martig\inst{4}\email{M.Martig@ljmu.ac.uk}
        \and G. van de Ven\inst{1}\email{glenn.vandeven@univie.ac.at}
        \and I. Mart\'in-Navarro\inst{2,3}\email{ignacio.martin@iac.es} \and R. Leaman\inst{1}\email{ryan.leaman@univie.ac.at}}

   \institute{
   University of Vienna, Department of Astrophysics, T\"urkenschanzstrasse 17, 1180 Vienna, Austria \and
   Instituto de Astrof\'{i}sica de Canarias (IAC), c/ V\'{i}a L\'{a}ctea s/n, La Laguna 38205, Spain\and
    Departamento de Astrof\'{i}sica, Universidad de La Laguna (ULL), Av. Astrof\'{i}sico Francisco S\'{a}nchez s/n 38200 La Laguna, Spain
    \and Astrophysics Research Institute, Liverpool John Moores University, 146 Brownlow Hill, Liverpool L3 5RF, UK
             }
   \date{Received September 30, 20XX}
 
  \abstract{We report the detection of Wolf--Rayet (WR) stars and diffuse interstellar bands (DIBs) in the nuclear star-forming rings of four nearby massive ($\mathrm{M}_{\star}\geq10^{10}\,\mathrm{M}_{\odot}$), spiral galaxies (NGC\,1097, NGC\,1365, NGC\,3351, and NGC\,5236) using MUSE observations. We identify broad C\,{\sc iii},$\lambda$5696 emission characteristic of late-type carbon-rich WR stars (WCL) and four DIBs at $\lambda\lambda$5780, 5797, 6284, and 6613. The WR regions coincide with areas previously identified by TIMER and PHANGS as hosting young ($\lesssim100\,\mathrm{Myr}$), yet anomalously metal-poor ($[\mathrm{Z/H}]\lesssim-1\,\mathrm{dex}$) stellar populations with negligible stellar reddening ($\mathrm{E(B-V)}_{\star}\approx0$). These properties are difficult to reconcile with the favoured prevalence of WCL stars in metal-rich environments and the association between DIB absorption and reddening. We thus develop an updated full spectral fitting routine incorporating WR and OB stellar templates, DIB absorption, and a revised treatment of stellar reddening. The anomalously metal-poor structures disappear, with inferred metallicities increasing by $\gtrsim1\,\mathrm{dex}$ to above solar values. The independently inferred reddening and DIB absorption maps exhibit close spatial correspondence, although the slopes of the DIB equivalent width-reddening relations vary by more than a factor of two between galaxies. Our results demonstrate that incomplete spectral modelling can introduce substantial, spatially coherent biases in stellar population properties and thus in the inferred chemical enrichment histories of galaxies. Our approach opens new avenues for investigating WR subtype demographics, stochastic sampling of the high mass-end of the initial mass function, and the physical conditions governing DIB carriers across diverse environments, while improving the interpretation of integrated spectra of star-forming galaxies at low and high redshifts.}


    \titlerunning{WR stars \& DIBs in star-forming rings}
    \authorrunning{A. Boecker et al.}

\maketitle

\nolinenumbers
%%%%%%%%%%%%%%%%%%%%%%%%%%%%%%%%%%%%%%%%%%%%%%%%%%%%%%%%%%%%%%
\section{Introduction}

Despite their small sizes, with typical radii of only a few hundred parsecs to $\sim1-2\,\mathrm{kpc}$ \citep{comeron10}, circumnuclear rings can host intense star formation and, in extreme cases, account for the majority of the total star formation rate of their host galaxy \citep{mazzuca08,song21}. They preferentially occur in more massive ($>10^{10}\,\mathrm{M}_{\odot}$) disk galaxies \citep{verwilghen25,emsellem26}, which primarily reflects the positive correlation between galaxy stellar mass and bar size \citep{erwin24}. They are thought to form in conjunction with a bar \citep[e.g.][]{regan03,knapen05}, whose non-axisymmetric gravitational potential exerts torques on the gas efficiently funneling it to the central regions \citep[e.g.][]{athanassoula92,athanassoula92_2,sormani15}. There, the gas can accumulate at high densities, as the orientation of orbital structure changes from parallel ($x1$-orbits) to perpendicular ($x2$-orbits) to the bar \citep{sormani24} resulting in bursts of intense star formation within the nuclear ring \citep{schinnerer23}. \par 
From a chemical evolution perspective, we may expect stellar populations in the central regions of barred galaxies exhibit somewhat flatter metallicity gradients than their unbarred counterparts, as bar-driven radial flows can transport lower metallicity gas from larger galactocentric distances into the central regions and thus promote efficient radial mixing \citep{friedli94,friedli95,zurita21}. However, the high star formation rates found in star bursting nuclear rings can lead to rapid subsequent chemical enrichment, potentially counteracting the dilution produced by the inflowing gas \citep{friedli94,chen23}. \par
Recent integral field unit (IFU) surveys using the MUSE (Multi-Unit Spectroscopic Explorer) instrument, like TIMER \citep{TIMER} and PHANGS \citep{emsellem22}, analyzed the stellar kinematics and populations of galaxies with such star forming nuclear rings. Using full spectral fitting (FSF) techniques \citep[pPXF:][]{ppxf1,ppxf2} and single stellar population (SSP) models \citep[E/MILES:][]{vazdekis10,vazdekis15,emiles}, they found that the stellar populations present in highly star forming regions, which appear as clusters or clumps along the nuclear ring, are young ($\lesssim100\,\mathrm{Myr}$), but also very metal-poor \citep[$\lesssim -1 \,\mathrm{dex}$; see:][]{Bittner20,rosado20,emsellem22,Pessa23,silvalima25}. These regions are even apparent in analysis restricted to metallicity sensitive wavelength regions \citep{nacho24_2} as well as in lower spatial resolution data from the TYPHOON survey \citep{sextl24,sextl25,sextl26}, albeit with a slightly higher metallicity ($\gtrsim-0.5\,\mathrm{dex}$), likely because of using different techniques and SSP models. Still, the combination of young ages with such low metallicities is peculiar, since the gas-phase metallicity in the central regions of these massive spiral galaxies with nuclear rings is typically solar or even super-solar \citep{sarzi07,diaz07,hoiting17,hernandez21,zamora26,Sanchezmenguiano26}. \par
Some of these studies have attributed these young and metal-poor stellar populations as a sign of inflow of metal-poor gas, either coming from the outer regions of the galaxy, caused by the bar itself or triggered by a nearby companion, or through a merger with a dwarf galaxy \citep{Bittner20,sextl24,sextl25,sextl26}. Others have interpreted this a systematic error mainly caused by the uncertain and poor parameter coverage of SSP models at ages below a few tens of Myr \citep{emsellem22,Pessa23}. \par
Generally, inflow of metal-poorer gas to the center is plausible, but it is hard to explain differences of $>0.5\,\mathrm{dex}$ in stellar metallicity that are localized to individual, highly star forming regions embedded within otherwise approximately solar-metallicity surroundings with this scenario. Assuming ideal mixing of the gas, diluting solar-metallicity gas by 0.5\,dex would require the addition of $\sim2.2$\footnote{The metallicity Z ($=\frac{\mathrm{M}_\mathrm{Z}}{\mathrm{M}_\mathrm{gas}}$, i.e. the ratio between the mass of metals and gas) before and after the inflow of gas is
\[
\mathrm{Z}_\mathrm{i} = \frac{\mathrm{M}_{\mathrm{Z},\,\mathrm{i}}}{\mathrm{M}_{\mathrm{gas},\,\mathrm{i}}} \ \mathrm{and} \
\mathrm{Z}_\mathrm{f} = \frac{\mathrm{M}_{\mathrm{Z},\,\mathrm{i}} + \mathrm{M}_{\mathrm{Z},\,\mathrm{infall}}}
{\mathrm{M}_{\mathrm{gas},\,\mathrm{i}} + \mathrm{M}_{\mathrm{gas},\,\mathrm{infall}}}
\] respectively. For pristine gas, i.e. $\mathrm{M}_{\mathrm{Z},\,\mathrm{infall}}=0$, and a metallicity decrease by 0.5\,dex this equates to 
\[\frac{\mathrm{M}_{\mathrm{gas},\,\mathrm{infall}}}{\mathrm{M}_{\mathrm{gas},\,\mathrm{i}}}
= 10^{0.5} - 1 \approx 2.2.\]
} the original gas mass in completely pristine material. Since any realistically inflowing gas is expected to be pre-enriched, an even larger gas mass would be required. Moreover, gas transported over several kiloparsecs is likely to undergo at least some degree of mixing with the surrounding, more metal-rich interstellar medium (ISM) and may also participate in star formation and subsequent chemical enrichment during its inward migration \citep{martel13}. In fact, even in the outer disks of these massive spiral galaxies, the gas metallicities are typically larger than $[\mathrm{Z}/\mathrm{H}]=-0.5\,\mathrm{dex}$ \citep{roy97,bresolin09,peotrodjojo19,brazzini24,pilyugin26}, which makes it nearly impossible to dilute solar-metallicity gas in the center by the required amount through simple mixing. An alternative scenario though is that metal-rich gas is preferentially expelled from nuclear star-forming rings through stellar feedback, thereby lowering the metallicity of the remaining gas. Indeed, both simulations and observations have demonstrated that supernova-driven outflows can be substantially more metal-rich than the ambient ISM \citep{melioli13,chisholm18}, and that intense star formation in nuclear rings can drive substantial outflows \citep{wood15,moon21}. However, whether such outflows can significantly reduce the metallicity of the remaining ISM in nuclear star-forming rings, rather than merely inhibiting further chemical enrichment through the preferential ejection of freshly synthesized metals, remains unclear. \par
 In case of a merger, a galaxy with the needed low-metallicity gas would be in the dwarf regime ($\mathrm{M}_{\star}\sim 10^{8}-10^{9}\,\mathrm{M}_{\odot}$) according to the mass-metallicity relation \citep{tremonti04}. Such a minor merger will unlikely deposit its entire gas reservoir directly in the central kiloparsecs of the main galaxy, as it is susceptible to tidal stripping \citep{kendall03,diteodoro14}. The interaction itself may nevertheless induce radial gas inflows of the host galaxy's own gas \citep[e.g.][]{byrnemamahit25}, however that gas would unlikely be metal-poor enough, as argued before. Alternatively, the metal-poor gas of the dwarf galaxy is first deposited in the outer disk \citep{sancisi08,hafen19}, but then it would be again subject to mixing with the host galaxy's more metal-rich ISM leading to the same basic dilution problem. \par
The FSF technique and the SSP models used to derive stellar population properties from these nuclear rings, were developed during earlier IFU surveys and thus optimized for either early-type galaxies \citep[e.g. ATLAS3D:][]{atlas3d} and/or lower quality data, that did not have enough spatial resolution to resolve these regions in star forming rings (\citealp[e.g. CALIFA:][]{califa,califa2}; \citealp[SAMI:][]{sami,croom21}). However, spiral galaxies in general and star bursting regions in particular, will have far younger populations than early-type galaxies as well as nebular emission from HII regions, which will complicate a reliable measurement of the stellar continuum. \citet{Pessa23} addressed this by extensive tests including younger SSP templates (down to 1\,Myr) and a possible contribution from nebular continuum. They indeed found that these two considerations have an influence on the recovered metallicity, however the effect was not significant enough to change the absolute values and the spatial structure of these metal-poor regions substantially. Recently, \citet{goncalves26} tested the influence of using SSP models based on theoretical spectra rather than empirical ones, which should provide a much better stellar parameter coverage for young ages. Metallicities in star forming rings derived with theoretical SSP models do not reach extremely metal-poor ($<-1\,\mathrm{dex}$) values as the ones computed with empirical libraries. They also produce a different spatial structure in metallicity of the ring itself. Furthermore, they find that the stellar metallicities derived with the theoretical models are compatible with the gas-phase metallicities, whereas the ones measured with the semi-empirical libraries are not. Lastly, \citet{sextl26} pointed out that the young metal-poor regions in these star forming rings are just a consequence of taking the light-weighted average metallicity in logarithmic scale computed across stellar populations with different ages. When they divide the stellar populations into young and old, and take the mass-weighted mean metallicity in linear scale, they find that the young population ($\leq300\,\mathrm{Myr}$) has above solar metallicity in the star forming clumps, whereas the old one ($>300\,\mathrm{Myr}$) is below solar. \par
Despite these recent developments, the actual physical reason why these localized regions appear as chemically peculiar in nuclear star forming rings is unknown. In this paper, we present evidence that the young, metal-poor stellar populations recovered with empirical SSP models overlap exactly with the presence of Wolf-Rayet (WR) stars. WR stars are evolved massive stars (zero-age main sequence mass: $\mathrm{M}_{\mathrm{ZAMS}}>25$) with very strong winds ($>1000\mathrm{km/s}$), which start to appear as early as 2\,Myr after the initial star burst \citep[see][for a review]{crowther07}. The two main sub-types, nitrogen-rich and carbon-rich WR stars, produce two distinct broad features in the optical spectrum of galaxies, which are referred to as the blue ($\sim4600-4700\,\AA$) and red bump ($\sim5700-5800\,\AA$) respectively \citep[e.g.][]{brinchmann08,gomez21}. \par
Furthermore, we also discover diffuse interstellar bands (DIBs) in the same nuclear rings, which partially overlap with the young, metal-poor populations/WR features. DIBs are approximately 600 absorption features \citep{hobbs08,hobbs09,fan19} of various strengths, widths and profile shapes \citep{macisaac22,ebenbichler24,maiz26} observed primarily at optical and near-infrared wavelengths, whose carriers remain unidentified in all but a few cases and are generally thought to be large, carbonaceous molecules \citep[see][for reviews]{herbig95,snow06}. They can be grouped into different families, within which individual bands typically exhibit tighter intercorrelations and respond similarly to the physical conditions of the ISM \citep{cami97,fan22}. The most prominent two families are $\sigma$- and $\zeta$-type DIBs \citep{krelowski87,krelowski88}. The former correlate strongly with the atomic hydrogen column density and are preferentially found in environments exposed to stronger ultra-violet (UV) radiation fields, whereas the latter exhibit a stronger dependence on the molecular hydrogen content and preferentially trace more shielded environments \citep{snow74,friedman11,vos11,fan17}. Most importantly though, DIBs appear along reddened sightlines \citep[e.g.][]{herbig93,friedman11}. This property can be used to inform the amount of reddening/extinction influencing the stellar continuum for the young, metal-poor regions, which was previously found to be ``abnormally'' low \citep{emsellem22}. \par
These clues in the data lead us to develop a new full spectral fitting procedure, based on pPXF and the EMILES SSP models, which we complement with theoretical spectra of WR and OB stars from the PoWR group \citep[Potsdam Wolf-Rayet:][]{graefner02,hamann03,sander15}. We show that this update produces improved and spatially consistent, metallicity, age and stellar reddening maps for galaxies hosting star forming nuclear rings. \par
This paper is organized as follow: In section \ref{sec:sample} we introduce the galaxy sample and briefly review the FSF procedure that leads to erroneous young, metal-poor regions in the star forming rings of these galaxies. We then present the discovery of WR stars and DIBs in section \ref{sec:wrdibs} and the updated FSF procedure in section \ref{sec:update}. In section \ref{sec:discuss}, we discuss the results focusing in particular on the improvements in the metallicity and reddening maps and the physical implications of WR and DIB measurements in external galaxies. Lastly, we give a summary in section \ref{sec:sum}.

%%%%%%%%%%%%%%%%%%%%%%%%%%%%%%%%%%%%%%%%%%%%%%%%%%%%%%%%%%%%%%
\section{Galaxy sample and literature analysis}\label{sec:sample}

We briefly describe the sample and data of four nearby galaxies with star forming nuclear rings that we will use throughout this study (section \ref{sec:data}). We also restate the full spectral fitting approach from the literature that produces young, metal-poor stellar populations in the nuclear rings of these galaxies (section \ref{sec:dap}) and give a brief note on stellar population averages (section \ref{sec:average}).

\subsection{MUSE \& HST data}\label{sec:data}

 In this study, we concentrate on NGC\,1097, NGC\,1365, NGC\,3351 and NGC\,5236 (M\,83), all of which are nearby ($d\approx 5-20\,\mathrm{Mpc}$), star-forming ($\mathrm{SFR} \approx 1-10\,\mathrm{M}_{\odot}/\mathrm{yr}$), relatively massive ($\mathrm{M}_{\star}\approx 10^{10}-10^{11}\,\mathrm{M}_{\odot}$) and fairly low inclination ($\lesssim 50^{\circ}$) barred spiral galaxies. As part of the TIMER (Time Inference with MUSE in Extragalactic Rings) survey \citep{TIMER}, they all integral field unit (IFU) data available, which was obtained with the MUSE (Multi-Unit Spectroscopic Explorer) instrument mounted at VLT-UT4 at Paranal in Chile. The data was taken in the Wide Field Mode (WFM) with no adaptive optics in the nominal wavelength range ($4750-9300\,\AA$). We downloaded the fully reduced data from the ESO Science Portal \footnote{\url{https://archive.eso.org/scienceportal/home}} (MUSE-DEEP collection, Program ID: 097.B-0640(A), PI: Gadotti) and refer the reader to \cite{TIMER} for details on the survey construction and data reduction. \par
 We chose these four galaxies as their nuclear regions exhibit highly star forming clumps that show extremely low stellar metallicities ($\sim -2\,\mathrm{dex}$) in an otherwise roughly solar metallicity environment, which was first revealed in the stellar population analysis by the original TIMER collaboration \citep[][see their Appendix C]{Bittner20}. For NGC\,1097 and NGC\,3351, these star forming clumps follow the nuclear ring structure, whereas for NGC\,1365 and NGC\,5236 their distribution is more irregular, however they are located along the $x2$-orbits and direction of inflow from the bar as traced by the dust lanes \citep[see][Figure 2]{TIMER}. Moreover, NGC\,1097 and NGC\,1365 have an Active Galactic Nucleus (AGN), being classified as Seyfert 1 and 2 respectively \citep[e.g.][]{ngc1097agn,ngc1365agn}, whereas NGC\,3351 and NGC\,5236 exhibit no (clear) signs of AGN activity \citep[e.g.][]{ngc3351agn,ngc5236agn}. \par
Additionally, NGC\,5236 has MUSE-WFM data available in the extended wavelength range $4600-9300\,\AA$ (MUSE-DEEP collection, Program ID: 096.B-0057(A), PI: Adamo), which we use to complement the data from TIMER. We also downloaded this fully reduced cube covering the galaxy's central region from the ESO Science Portal and we refer the reader to \citet{DB2022} for more details. The advantage of the extended wavelength range is that it covers the blue bump WR feature, which is otherwise missed with the nominal wavelength range for low redshift targets. Unless explicitly stated, we show results for the nominal wavelength dataset for NGC\,5236, as the TIMER data is deeper. \par
For further analysis, we perform Voronoi binning \citep{Voronoi} of the MUSE cubes to a specific target signal-to-noise ratio (SNR) measured in the observed wavelength range between $5300\,\AA$ and $5500\,\AA$ avoiding any strong emission lines. The target SNR should achieve a good compromise between the quality of the observed spectra and the spatial resolution of the stellar population quantities. We therefore chose a target SNR of 100 following the TIMER survey \citep{Bittner20}. However, we emphasize that we also conducted the majority of the analysis presented in this work with a target SNR of 35 and 200, which were used by the PHANGS team \citep{emsellem22} and \citet{sextl26} respectively for their stellar population analysis. We explicitly checked that all our derived stellar population maps show the same structures regardless of the adopted target SNR given the same full spectral fitting setup. In this step, all binned spectra (and their variances) are logarithmically re-binned in wavelength. \par
Lastly, for visualization purposes only we show color images constructed from HST/WF3 (Hubble Space Telescops/Wide Field Camera 3) data using F335W/F555W/F814W filters. The publicly available data comes from the PHANGS-HST survey \protect\citep{phangs_hst}\protect\footnote{\url{https://archive.stsci.edu/hlsp/phangs}} for NGC\,1097, NGC\,1365 and NGC\,3351 and from \citet{m83_hst}\protect\footnote{\url{https://archive.stsci.edu/prepds/m83mos/}} for NGC\,5236. The color compositing was done with the \texttt{multicolorfits}\footnote{\url{https://github.com/pjcigan/multicolorfits/tree/master}} package using ``lab/screen'' mode and blend as well as the Okabe-Ito palette\footnote{\url{https://jfly.uni-koeln.de/color/##pallet}}. This ensures a more colorblind friendly and hue preserving image instead of classic RGB.

\subsection{Full spectral fitting that produces young, metal-poor regions}\label{sec:dap}

To validate our new approach of fitting these young, star-bursting regions presented in this study, we reproduce previous literature results that recover young, metal-poor regions in star-forming rings \citep{Bittner20,rosado20,emsellem22,Pessa23}. These studies all essentially use the \texttt{gist} pipeline \citep{bittner19}, which is based on the full spectral fitting (FSF) code \texttt{pPXF} \citep{ppxf1,ppxf2,ppxf3}, to derive stellar population and kinematic maps from the MUSE data. Therefore, we briefly repeat here the pPXF approach that leads to young, very metal-poor regions with zero extinction in the nuclear rings of these galaxies. \par
We mostly follow the procedure outlined in \citet[][i.e. the PHANGS-DAP]{emsellem22} fitting in the wavelength range from $4800-7000$\,\AA\ ($4620-7000$\,\AA) for the nominal (extended) MUSE data. For all fits, we mask out major emission lines (all in table 2 of \citealp{emsellem22} plus He\,{\sc i}\,$\lambda$6678), Na\,\textsc{I}\,D and sky residuals (as described in their sections 5.2.3 \& 5.2.4). As the noise vector, we give pPXF the wavelength-dependent error calculated from the variance cube and take into account the MUSE line-spread function as parametrized by \citet{bacon17}. We do not use regularization in any fit. This choice does not affect any results present here, as we are only interested in stellar population averages. \par
We first perform a pPXF fit that includes a reddening law following \citet{Calzetti00} and a multiplicative polynomial of degree 12. This initial fit serves only to provide preliminary stellar kinematics for the subsequent reddening fit and are not used to construct the final stellar kinematic maps. This step follows more closely the pPXF setup of \citet{silvalima25} than that of the PHANGS-DAP \citep{emsellem22}, which initially determines the stellar kinematics using an additive polynomial before fitting the reddening without polynomials. \par
Thus, in the second pPXF fit, we fix the stellar kinematics to the preliminary solution and determine the stellar reddening, $\mathrm{E(B-V)_{\star}}$, without including any polynomials. The resulting reddening is then held fixed in all subsequent fits. The third fit determines the final stellar kinematics, allowing them to vary freely while including an additive polynomial of degree 12. The resulting line-of-sight velocity distribution (LOSVD) parameters are subsequently held fixed. Finally, we determine the optimal linear combination of SSP templates to derive the stellar population properties. For this fourth fit, we replace the additive polynomial with a multiplicative polynomial of degree 12, while keeping both the stellar kinematics and reddening fixed. \par
For all pPXF fits, we use EMILES SSP models \citep{emiles} with a \citet{chabrier} IMF and BaSTI isochrones \cite{basti} supplemented by the super-young EMILES models \citep{asad17}, which use isochrones from \citet{bertelli94}. In total, we use 96 models with $\mathrm{ages} = [$0.006, 0.01, 0.016, 0.03, 0.05, 0.08, 0.15, 0.25, 0.40, 0.60, 1.0, 1.75, 3.0, 5.0, 8.5, 13.5]$\,\mathrm{Gyr}$ and $[\mathrm{M/H}]=[-1.49$, $-0.96$, $-0.35$, 0.06, 0.26, 0.4]$\,\mathrm{dex}$\footnote{Note that the super-young EMILES models have slightly different metallicites due to the different set of isochrones. We linearly interpolate them to match the metallicity values of the fiducial EMILES-BASTI models. The SSP models with ages of 0.006, 0.01 and 0.016\,Gyr follow the \citet{bertelli94} isochrones and the rest uses \citet{basti}.}. \citet{emsellem22} do not use the super-young models, but \citet{Pessa23} shows that they bring a small improvement in the ``young and very metal-poor'' regions\footnote{Even though the inclusion of these super-young SSP models raised the metallicity in the problematic regions in \citet{Pessa23}, it did not bring the metallicity of the metal-poor clumps in spatial coherence with the surrounding stellar populations. Hence, they resorted to excluding all SSP templates with metallicities below $-1\,\mathrm{dex}$, which increases the overall recovered mean metallicity by construction.}. \par
With this procedure we are recovering the same young ($\lesssim100\,\mathrm{Myr}$), but very metal-poor ($<-1\,\mathrm{dex}$) star-forming regions with zero extinction in the nuclear rings of these galaxies. This is insensible from a chemical evolution point of view, since the underlying old stellar populations (several Gyr) in these galaxies are around solar metallicity. We will compare the stellar populations of this ``PHANGS-DAP"-like analysis to our updated pPXF procedure in sections \ref{sec:update} \& \ref{sec:discuss} in more detail. We also note that \citet{sextl26} follows a different approach, reporting that these young, extremely metal-poor regions are simply an artifact of averaging metallicities over both young and old populations. We will compare this approach to our results in section \ref{sec:discuss1}.

\subsection{A note on stellar population averages}\label{sec:average}

In the literature, stellar population maps, i.e. average ages and metallicities per spaxel, measured from IFU data are presented in different ways. There is a choice between light-weighted and mass-weighted quantities and whether ages and metallicites are averaged over their linear or logarithmic values. Whereas mass-weighted, linear averages make the most sense from a physical perspective and are readily comparable to simulations, light-weighted averages of logarithmic age and metallicity can help to highlight the contribution of young and metal-poor populations. This is why we choose to show the latter (in the V-band) throughout this study, unless otherwise stated. However, to be clear, this choice is purely for visual aid and does not change any actual astrophysical interpretation. Throughout this study, we use $\mathrm{Z}_{\odot}=0.02$.

\begin{figure*}
\centering
\includegraphics[width=\textwidth]{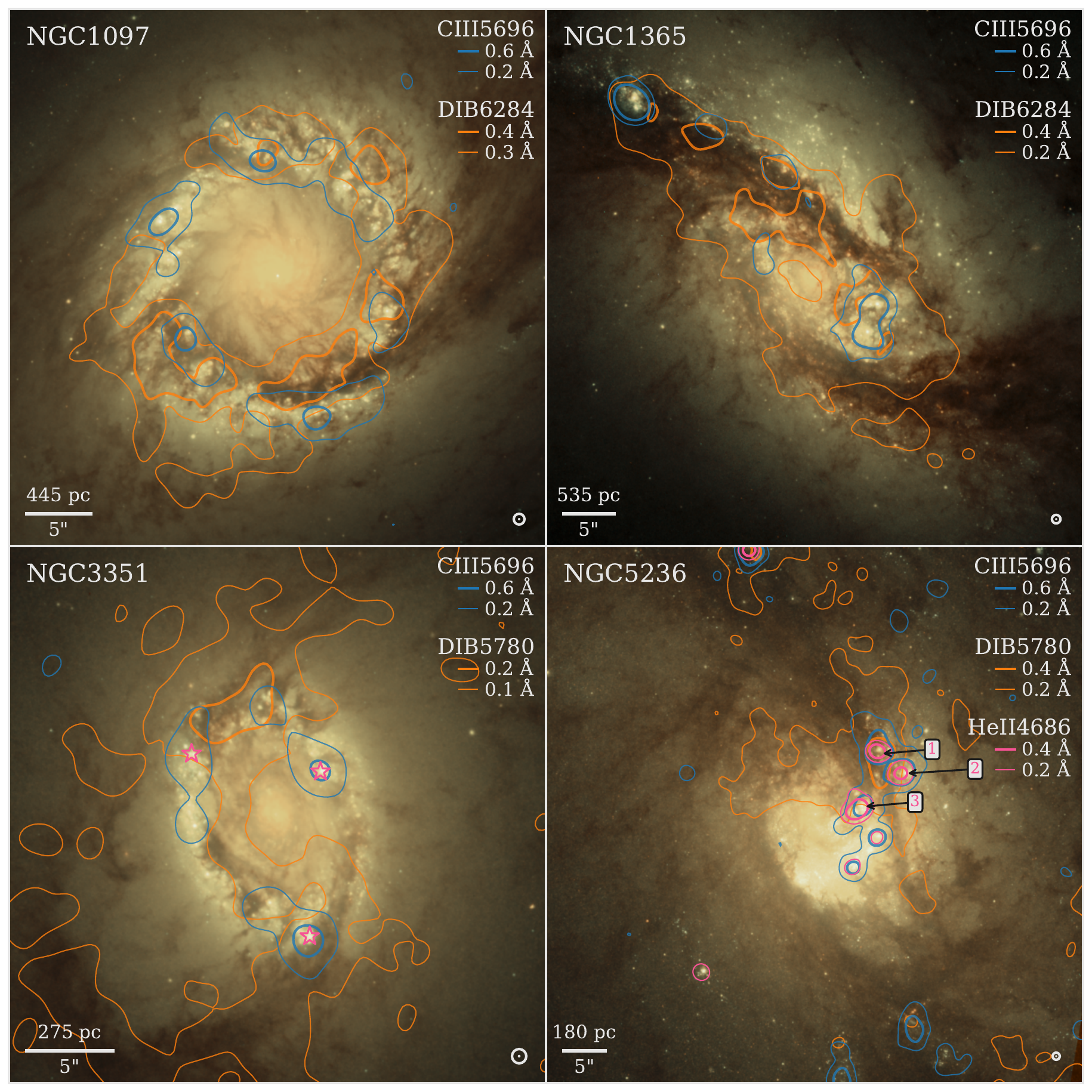}
\caption{Wolf-Rayet (WR) and diffuse interstellar band (DIB) regions as traced by C\,{\sc iii}\,$\lambda$5696 \textit{emission} and DIB\,$\lambda$5780 or DIB\,$\lambda$6284 \textit{absorption} measured from MUSE data for NGC\,1097, NGC\,1365, NGC\,3351 and NGC\,5236 in \textit{orange} and \textit{blue} contours respectively. The contours were smoothed with a three-pixel-wide Gaussian kernel for better visualization and represent constant equivalent widths at different levels for each galaxy. For NGC\,5236 we also show He\,{\sc ii}\,$\lambda$4686 emission with \textit{pink} contours measured from the MUSE data with extended wavelength coverage. We also highlight three particular regions in NGC\,5236, with region~1 being the most embedded in dust since it shows the weak DIB\,$\lambda$6613, and region~3 having the most prominent blue bump with clear N\,{\sc iii}\,$\lambda\lambda$4634,\,4641\/,42 emission. Underneath are color images constructed from HST/WF3 data using F335W/F555W/F814W filters. The field-of-view is $40^{\prime\prime}$, $50^{\prime\prime}$, $30^{\prime\prime}$ and $60^{\prime\prime}$ for NGC\,1097, NGC\,1365, NGC\,3351 and NGC\,5236 respectively. The two circles in the lower right corner represent a generic MUSE and HST PSF of $0.8^{\prime\prime}$ and $0.08^{\prime\prime}$ respectively. The pink stars in NGC\,3351 highlight the young and ``erroneously extremely metal-poor and low extinction'' regions pointed out by \citet{emsellem22}, which lie exactly at peak C\,{\sc iii}\,$\lambda$5696 emission. Hence, these chemically inconsistent regions (compared to the rest of the galaxy) are due to the presence of WR stars. The presence of DIBs generally follow the dust lanes, which is expected. We also note that while all WR regions are bright, some are embedded in regions where diffuse interstellar bands (DIBs) are present, whereas others are not. Consequently, the former must exhibit some amount of reddening.}
\label{fig:hst}
\end{figure*}

\section{New clues about peculiar regions lies in the data}\label{sec:wrdibs}

In this section, we provide empirical evidence through the detection of carbon-rich Wolf-Rayet (WR) stars and diffuse interstellar bands (DIBs) that the star-forming clumps in the nuclear rings of the presented galaxies have to be more metal-rich and also affected by reddening. \par

\subsection{Presence of WCL stars advocate metal-rich environments}\label{sec:cem}

Through an extensive examination of the data with \texttt{QFitsView}\footnote{\url{https://www.mpe.mpg.de/~ott/QFitsView/}} we noticed the presence of broad C\,{\sc iii}\,$\lambda$5696 emission in several highly star-forming clumps along the nuclear rings. Broad C\,{\sc iii} emission is a predominant sign of carbon-rich WR (WC) stars in general. These stars are essentially absent in environments less metal-poor than the Small Magellanic Cloud \citep[$\lesssim-0.7\,\mathrm{dex}$; see][Figure 3]{crowther07}. For half-solar metallicity environments, like the Large Magellanic Cloud, nitrogen-rich WR (WN) stars dominate for WC stars by a factor of 5, whereas for the solar neighborhood the ratio of WC to WN stars is close to one \citep{hadfield07b}. The strong metallicity dependence of stellar winds and thus the amount of mass loss is thought to be responsible for this observed trend \citep{crowther07}. Therefore, the mere presence of WC stars puts an empirical lower bound on the metallicity in these star-forming regions of around $-0.7\,\mathrm{dex}$. \par
Furthermore, with visual inspection only it became clear that in virtually all of the star-forming clumps in the nuclear rings the C\,{\sc iii}\,$\lambda$5696 emission is much stronger than any C\,{\sc iv}\,$\lambda\lambda$5801,\,12 emission. This indicates the dominant presence of late-type WC (WCL) stars over early-types (WCE), which become more common in (super)-solar metallicity environments \citep[see][]{crowther04,crowther06,hadfield08}. The reason for the shift in sub-types is likely the increased wind density at high metallicity, which promotes more effective recombination of C\,{\sc iv} \citep{crowther07}. \par
To quantify the amount of C\,{\sc iii}\,$\lambda$5696 emission in the MUSE data, we fit a Gaussian (using pPXF) to the line after finding the best-fit stellar continuum with the procedure described previously\footnote{Even though the stellar populations measured in these regions are technically wrong with the procedure outlined in section \ref{sec:dap}, the stellar continuum still gives an adequate level for measuring the emission line flux in this region, and we do it this way simply for convenience.}. Instead of subtracting the fitted stellar continuum though, we keep it fixed by giving it to pPXF as the \texttt{sky} keyword. The fitted lines are all broad (> 500\,km/s), as expected for WR winds\footnote{We remove badly fitted lines and/or artifacts by filtering out regions that have a) measured velocity dispersions below 100\,km/s or above 800\,km/s (1000\,km/s for NGC\,5236), b) velocities for the line is 500\,km/s above/below the stellar velocity in the corresponding Voronoi bin and c) the spaxel SNR is below 15.}. We show the resulting equivalent width contours in Figure \ref{fig:hst} over the color images from HST data as described in section \ref{sec:data}. \par
In case of NGC\,3351, we indicate the three regions pointed out by \citet[see their Figure 24]{emsellem22}, which were flagged for having an ``abnormally low extinction''. Since these regions are a few million years old \citep[see e.g.][Figure 8]{calzetti21}, but are more than one dex more metal-poor than their surrounding stellar populations, they are inconsistent with our understanding of chemical enrichment in galaxies. The authors attributed this to systematics in the derivation of stellar population at this young age regime. It is clear from Figure \ref{fig:hst} that these regions overlap exactly with peaks in C\,{\sc iii}\,$\lambda$5696 emission and hence the presence of WC stars (see section \ref{sec:discuss1} for the exact overlap of all erroneous metal-poor regions with the presence of WR stars in all four galaxies). Because these types of stars are not included in the (E)MILES SSP models, pPXF tries to compensate for their blue continua with templates that have the largest blue flux, which are the youngest and most metal-poor SSP templates. This also explains why neither the addition of younger templates ($\ll 30\,\mathrm{Myr}$, but $>6\,\mathrm{Myr}$, which is still too old; see also \citealp{sextl26}) nor the inclusion of nebular continuum \citep[see the appendix of][for extensive tests]{Pessa23} worked. None of the applied empirical libraries include WR stars, and while the nebular continuum unarguably plays a role, it does not add a substantial amount of blue flux in the wavelength regime covered by MUSE \citep[see e.g.][]{Gunawardhana20}. \par
Apart from the red bump (C\,{\sc iii}\,$\lambda$5696 and C\,{\sc iv}\,$\lambda\lambda$5801,\,12), the blue bump is an important diagnostic for the presence of WR stars, because it includes the He\,{\sc ii}\,$\lambda$4686 line, which is typically the first line measured to identify WR stars \citep[e.g. via narrow-band imaging][]{hadfield05,hadfield07,bibby12,gomez21,dellabruna22}. Furthermore, this wavelength region gives us a diagnostic about the presence of WN stars via N\,{\sc iii}\,$\lambda\lambda$4634,\,4641,\,42 (late-types) and N\,{\sc iv}\,$\lambda\lambda$4603,\,4619 (early-types), since the red bump is exclusively produced by WC stars\footnote{In the blue bump, contribution of WC can also be visible via C\,{\sc iii}\,$\lambda\lambda$4647,\,4650/\,51  and C\,{\sc iv}\,$\lambda\lambda$4658, but it is less clear than the red bump.}. Unfortunately, the blue bump is not in the MUSE nominal wavelength range for these nearby galaxies. Only for NGC\,5236, there is MUSE data in the extended wavelength mode, which only just covers the blue bump. The resulting He\,{\sc ii}\,$\lambda$4686 emission for this galaxy is also shown as equivalent width contours in Figure \ref{fig:hst}. Reassuringly, they overlap with the C\,{\sc iii}\,$\lambda$5696 emission, confirming WR star presence. \par
Using the reddening corrected C\,{\sc iii} flux and line luminosities calibrated from Milky Way (MW) WR stars from \citet[][Table 2 \& 4]{Crowther23}, we estimate roughly between $10-40$ WC stars in each of the five central WR regions in NGC\,5236. Especially, region~3 has the most prominent blue bump, for which we also detect N\,{\sc iii}\,$\lambda\lambda$4634,\,4641 emission. Thus, we additionally use N\,{\sc iii} for region~3 to check the number of WN stars, arriving at a ratio of WC/WN stars of around $\sim 1$, which is spot-on the median for the entire disk of NGC\,5236 \citep[see][however they do not study the nuclear region covered here]{hadfield05}. For all other regions, we were not able to measure significant N\,{\sc iii}\,$\lambda\lambda$4634,\,4641 emission, and thus assume the dominant presence of WC stars, especially late-types, which is well-established for NGC\,5236 \citep{crowther04}. In section \ref{sec:discuss3}, we will present a more thorough and detailed analysis of the number of WR stars in NGC\,5236 and the other three galaxies. \par
All in all, the sheer presence of WCL stars as traced by their C\,{\sc iii}\,$\lambda$5696 emission demonstrates in a model independent way that these nuclear star-forming rings cannot be metal-poor ($\lesssim-1\,\mathrm{dex}$).

\subsection{Presence of DIBs indicate extinction in star-forming regions}

Another peculiarity pointed out by \citet{emsellem22} about the metal-poor regions in NGC\,3351 (see Figure \ref{fig:hst}, pink stars), is that the measured stellar $\mathrm{E(B-V)}$ is practically zero creating a stark discontinuity in the reddening map measured from full spectral fitting with the procedure described in section \ref{sec:dap}. While \citet{sextl26} argued that low extinction values are expected because stellar winds can clear the dusty surroundings of regions within a few Myr, their extinction map (their Figure 3) still shows some reddening. In two of the three regions, they find $\mathrm{E(B-V)_{\star}\approx0.1-0.3}$. \citet{calzetti21} finds some amount of reddening ($\mathrm{E(B-V)_{\star}\sim 0.2}$) in all three regions. They modeled the SED from far-UV to submillimeter for the star-forming ring of NGC\,3351, which should be much more sensitive to the overall extinction/reddening\footnote{We use the words reddening and extinction interchangeably here, since we adopt $\mathrm{R}_{\mathrm{v}}=4.05$ from \citet{Calzetti00}.}. \par
We provide another, more model independent clue, on the extinction of these regions. Since DIBs are tightly correlated with reddening, $\mathrm{E(B-V)}$, \citep[e.g.][]{friedman11,yuan12,kos13,puspitarini13}, their mere detection in observed spectra in the problematic regions will almost certainly guarantee a non-zero reddening along the line-of-sight (however, the opposite does not have to be true necessarily). \par
In the MUSE data (until 7000\,\AA), we confidently detect four different DIBs at 5780, 5797, 6284 and 6613\,\AA, the strongest one being the one at 6284\,\AA. DIBs at 5780 and 6284\,\AA\ belong to the $\sigma$-type DIBs, and DIB\,$\lambda$5797 and $\lambda$6613 are $\zeta$-type DIBs. \par
We again use pPXF to fit a Gaussian (in absorption this time) to DIB\,$\lambda$6284, while keeping the best-fit stellar template fixed. Because DIB\,$\lambda$6284 is very close to possible [O\,{\sc i}]\,$\lambda$6300 emission from the galaxy itself as well as possible [O\,{\sc i}] sky residuals from, we model them together. To make the fit more robust, the velocity of the galaxy intrinsic lines has to be $\pm 100\,\mathrm{km/s}$ of the stellar one, while the sky line is fixed. For NGC\,3351 and NGC\,5236 however, we fit for DIB\,$\lambda$5780, since the redshift of the galaxy causes DIB\,$\lambda$6284 to directly overlap with the sky line at [O\,{\sc i}]\,$\lambda$6300 making a robust measurement impossible. We show the resulting equivalent width contours also in Figure \ref{fig:hst}. \par
It is apparent that some regions where we see WR stars, overlap with the detection of DIBs, while others do not. In the eastern and southers ``peculiar'' region from from \citet{emsellem22} in NGC\,3351, we find n equivalent width of $0.1\,$\AA\ for DIB\,$\lambda$5780. This roughly corresponds to $\mathrm{E(B-V)}\approx0.2$ \citep{friedman11,kos13}, which is consistent with \citet{calzetti21} and \citet{sextl26}. For the western region, there is no significant overlap. However, the non-detection/absence of DIBs does not necessarily imply a zero dust column along the line-of-sight, as DIB absorption also depends on the local environment of the ISM, such as the radiation field and the cloud density \citep{snow06,vos11}. \par
In case of NGC\,5236, region~1 in Figure \ref{fig:hst} is very interesting, since it shows the strongest detection of DIBs of all galaxies analyzed here. We will show in more detail later in section \ref{sec:dibs}, that this region even shows the DIB\,$\lambda$6613, which is a very narrow DIB (see also Figure \ref{fig:dibs}). The mere equivalent width of $0.1\,$\AA\, which we measure in this region, can already imply $\mathrm{E(B-V)}$ values of up to 0.5 \citep{kashuka16}. \par
We thus detect the presence of DIBs in many of the regions where past studies have found a reddening of zero. This confirms that past FSF pipelines return erroneous values for young star-forming regions, with biases affecting both the metallicity and reddening measurements.

\section{An updated FSF procedure for young, SF regions}\label{sec:update}

We have identified significant contribution from WR stars in the star forming nuclear rings as well as the presence of DIBs, we use this as guidance to update the pPXF routine to return more meaningful results from full spectral fitting of these spiral galaxies. For clarity, we now describe the full updated procedure and give the justification of each step in the sections that follow. \par
\textbf{Templates update:} In addition to the EMILES SSP (+super-young) models from section \ref{sec:dap}, we supply pPXF with the latest WR and OB star models from the PoWR group\footnote{\url{https://www.astro.physik.uni-potsdam.de/~wrh/PoWR/powrgrid1.php}}. We select all models for WC \citep{sander12}, WN \citep[hydrogen-rich and hydrogen-poor late-types and early-types][]{hamann04,todt15} and OB (\citealp{hainich19} with mass-loss rates from \citealp{vink01}) stars with MW, i.e. solar, metallicity. These model atmospheres account for non-LTE effects, metal line blanking and spherical expansion needed to predict synthetic spectra of hot stars with winds. Since the flux of the EMILES SSPs is normalized to one solar mass, we also scale the PoWR models by their corresponding mass to be somewhat consistent\footnote{Note that for the WR models the stellar mass is not an independent parameter, since the spectrum does not originate in the star's photosphere \citep{schmutz89}.}. Including the PoWR templates increases the total number to 966. We only use the PoWR stellar spectra in the fitting process, where we detect a significant presence of WR stars. This is the case, if a corresponding spaxel lies within the $0.2\,$\AA\ equivalent width contour of the C\,{\sc iii}\,$\lambda$5696 emission measured in section \ref{sec:cem}. \par
\textbf{pPXF procedure update}:
\begin{enumerate}[nosep]
    \item Wavelength regions of DIB locations at $\lambda$5780, $\lambda$5797 and $\lambda$6284 are either masked out with a 20\,\AA\ (35\,\AA\ for DIB\,$\lambda$6284) window or included in the fitting process as additional absorption features\footnote{For simplicity, we model the DIBs as negative emission lines within the pPXF framework. However, DIB absorption is intrinsically multiplicative rather than additive. Our approach is only valid for small optical depths $\tau\ll1$, for which the transmission can be approximated as $e^{-\tau} \approx 1-\tau$, and assumes that the underlying stellar continuum varies only weakly across each DIB. We plan to improve this in future work.}. For the latter, we assign different kinematic components for DIBs belonging to the $\sigma$-type (DIB\,$\lambda$5780 and DIB\,$\lambda$6248) or $\zeta$-type (DIB\,$\lambda$5797 and DIB\,$\lambda$6613). Their velocities have to be within $\pm100\,\mathrm{km/s}$ of the stellar one and the upper bound for their velocity dispersion is 300\,km/s and 100\,km/s for $\sigma$ and $\zeta$ DIBs respectively.
    \item Before the first pPXF fit, we decrease the noise vector given to pPXF by ten in specific absorption regions. They are centered on observed wavelengths of the Mgb+Fe5270+Fe5335 index region ($5145-5350\,$\AA), He\,{\sc i}/\,Fe\,{\sc ii}\,$\lambda\lambda$4922/\,23 ($40\,$\AA\ window) and the Fe\,{\sc i}+Ca\,{\sc i}+Ba\,{\sc ii} complex at around $6494\,\AA$\ ($40\,$\AA\ window). If DIBs are fitted simultaneously, we also decrease the noise vector in a $30\,$\AA\ window around DIB\,$\lambda$5780 and DIB\,$\lambda$5797. The initial fit is then conducted with free reddening and includes a 12-degree multiplicate polynomial. Reducing the noise vector in the specific regions and giving pPXF maximal flexibility to account for continuum variations provides already a good first guess for the stellar kinematics and stellar populations.
    \item After this initial fit, we determine $\mathrm{E(B-V)}_{\star}$. For this, we fix the kinematics and construct an optimal template from the best-fit, essentially fixing the stellar populations (and DIBs). The noise vector is changed back to its original values for the remainder of the procedure. We fit only for reddening using a \citet{Calzetti00} law and the starting guess for $\mathrm{E(B-V)}$ is taken from result of the initial fit. In this step, we do not include any polynomials.
    \item For the last pPXF, we fix the reddening to the $\mathrm{E(B-V)}_{\star}$ recovered from the previous step. The kinematics are unfixed, but the initial guess for the kinematics is updated to the value from step~1. All SSP/stellar templates (and DIBs) are supplied again. We only include a multiplicative polynomial of degree 12. There is no separate fit for kinematics and stellar populations, as we did not find any substantial difference between a separate pPXF fit for stellar kinematics with an additive polynomial and the stellar populations \citep[as opposed to e.g.][]{sanchezblazquez06}.
\end{enumerate}
All unmentioned information needed to fit the spectra remained the same as described in section \ref{sec:dap}. From here on now, we show results that follow this updated routine unless otherwise stated. \par
In short, the addition of WR and OB templates is the main fix to the extremely metal-poor regions, which we will justify in detail in section \ref{sec:wr}. The erroneously metal-poor regions can be improved further by including DIBs during the fitting processes (step~1), which is shown in section \ref{sec:dibs}. Step~3 provides non-zero $\mathrm{E(B-V)_{\star}}$ values in the problematic young regions and an overall more consistent reddening map (see section \ref{sec:red}).

\begin{figure*}[h!]
\centering
\includegraphics[width=\textwidth]{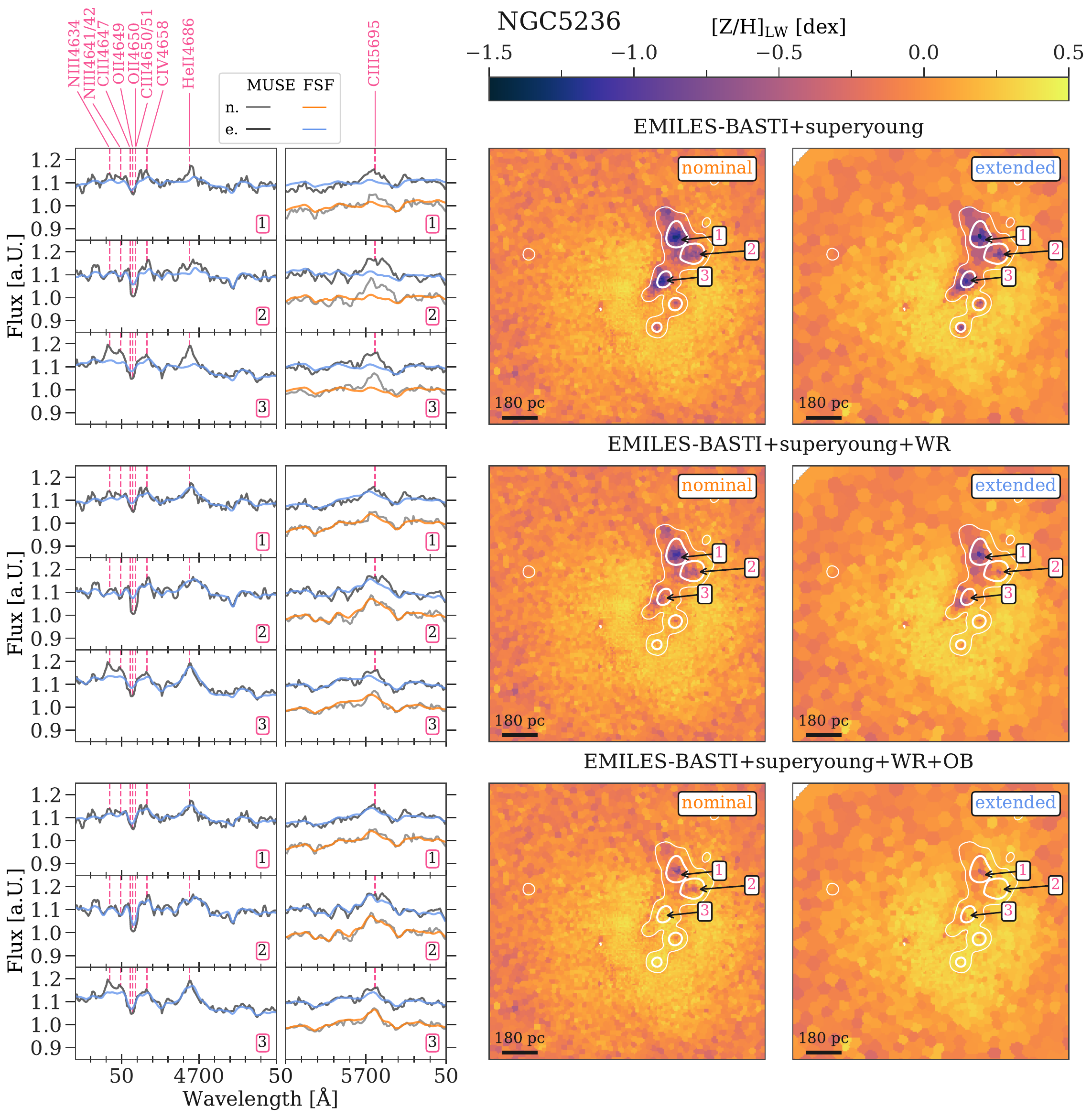}
\caption{\textit{From top to bottom}: The successive disappearance of extremely metal-poor regions is apparent for the central $40^{\prime\prime}$ of NGC\,5236 when the EMILES SSP models are expanded by the PoWR WR and OB stellar templates during the full spectral fitting (FSF) analysis. \textit{Left column}: The left and right panels show the blue and red bump respectively. The observed spectra of three peculiar regions highlighted from Figure \ref{fig:hst} are shown in \textit{light} and \textit{dark gray} for the nominal and extended wavelength range MUSE data respectively. The corresponding spectral fits are marked in \textit{orange} and \textit{blue}. Emission/absorption lines important for the WR/OB population are annotated in \textit{pink}. \textit{Right column}: The corresponding resulting light-weighted mean stellar metallicity maps for the nominal (\textit{left}) and extended (\textit{right}) data are presented. The white contours mark the equivalent widths at $0.2\,$\AA\ (\text{thin lines}) and $0.6\,$\AA\ (\text{thick lines}) for C\,{\sc iii}\,$\lambda$5696 from Figure \ref{fig:hst}. Overall the extended data shows more improvement in term of higher metallicities due to the additional constraints resulting from the blue bump.}
\label{fig:wrob}
\end{figure*}

\subsection{Fitting WR and OB features}\label{sec:wr}

We opt to expand the EMILES SSP (+super-young) models with individual stellar templates, despite this formally breaking the single stellar population assumption. Still, there are several (theoretical) models that instead incorporate the contribution of WR stars self-consistently at the SSP level and extend to ages younger than $\sim10,\mathrm{Myr}$ (e.g. STARBURST99: \citealp{starburst99}; HR-pyPopStar: \citealp{pypop1,pypop2}; FSPS: \citealp{conroy09,conroy10}; BPASS: \citealp{bpass}). However, we find that none of these models can simultaneously reproduce the features of both the blue and red bump with sufficient accuracy, although they do not recover extremely metal-poor regions like the empirical ones \citep[see also][for similar findings]{goncalves26}. We refer the reader to Appendix \ref{appendix:models}, where we show and discuss fits and recovered stellar population maps with these SSP models. \par
Thus, in the following two sections (\ref{sec:met} \& \ref{sec:ages}), we show that our approach can fit the blue and red bump well simultaneously making the metal-poor regions almost entirely disappear while maintaining consistent average ages.

\subsubsection{Metallicity improvement}\label{sec:met}

In Figure \ref{fig:wrob} we demonstrate how the metal-poor regions in the recovered metallicity maps start to become more metal-rich when successively including the PoWR WR and OB templates in addition to the EMILES-BASTI (+super-young) SSP models. We show this improvement for NGC\,5236 as an example, because we have the MUSE data with the nominal (left panels) and extended (right panels) wavelength coverage available for this galaxy. These results were obtained with masked-out DIB features. We calculate the light-weighted (logarithmic) average metallicity only from EMILES models \emph{even} when including the WR and OB stellar templates, since we want to see whether pPXF selects more (young) metal-rich EMILES models if we account for the spectral features produced by these stars. We emphasize here that the C\,{\sc iii}\,$\lambda$5696 contours perfectly enclose erroneously metal-poor regions in case of the fit with the EMILES SSP models only. \par
The inclusion of WR templates alone already improves the metal-poor regions significantly by providing good matches to the WR features in the blue and red bump. However, the fit to the C\,{\sc iii}/O\,{\sc ii} absorption complex in the blue bump, which is strong in OB-type stars, remains poor. This is because the super-young EMILES models start at 6\,Myr, which is not young enough for these star forming regions. Assuming single stellar evolution, the first WR stars in high metallicity environments can appear about 2\,Myr after an instantaneous burst of star formation and last until roughly $5-8$\,Myr \citep[see e.g.][]{schaerer98,crowther07}\footnote{Note that stellar rotation \citep{meynet05} and binary evolution \citep{eldrige09,xiao18} can shift these timelines as well.}. We therefore also expect a significant contribution of OB stars younger than 6\,Myr to the integrated spectrum, which are not captured with the EMILES SSPs, since these models were not constructed with very young ages in mind \citep[see also][for the influence on the recovered metallicity when including very young SSPs]{sextl26}. \par
After also including the OB templates, the fit to the C\,{\sc iii}/O\,{\sc ii} absorption complex improves significantly. Still, the model cannot fully reproduce the observed absorption depth, which may hint towards these young stars actually having super-solar metallicity. For all regions ($1-3$), but in particular for region~2, the fit to the C\,{\sc iii}\,$\lambda$5696 line also improves with the OB stars included. Only for region~3, the N\,{\sc iii}\,$\lambda\lambda$4634,\,4641\/,42 emission lines cannot be fully reproduced by the models. The recovered metallicity map is now mostly metal-rich, showing a much better spatial coherence to the rest of the galaxy. Overall, the improvement is better for the extended wavelength data, because the blue bump provides more constraints on the WR and OB population. We note here, that if the DIB features were simply ignored, i.e. neither masked out nor modeled as absorption features during the fit, the recovered metallicity would be more metal-poor, especially in region~1 (see section \ref{sec:dibs} for more details). \par
From the star, we assumed that the WR and OB stars have solar metallicity, which is the highest metallicity available from the PoWR models. We find that giving pPXF the entire WR and OB star grid with all available metallicities will create too many degeneracies, since the total amount of templates with only solar metallicity is already around one thousand. Even though the choice of solar metallicity is well justified through the detection of mainly late-type WC stars as shown in section \ref{sec:cem} and the fact that NGC\,5236 is known to be (super-)solar in its center in both stars and gas \citep[see e.g.][]{hernandez19,hernandez21}), we still repeated the fits with WR and OB templates for LMC metallicity (half solar). We show the results in Figure \ref{fig:lmc} in the Appendix. In short, the recovered metallicity maps are very similar between the LMC and MW models, but the LMC models produce the blue and red bump features less well. 

\begin{figure}
\centering
\includegraphics[width=\columnwidth]{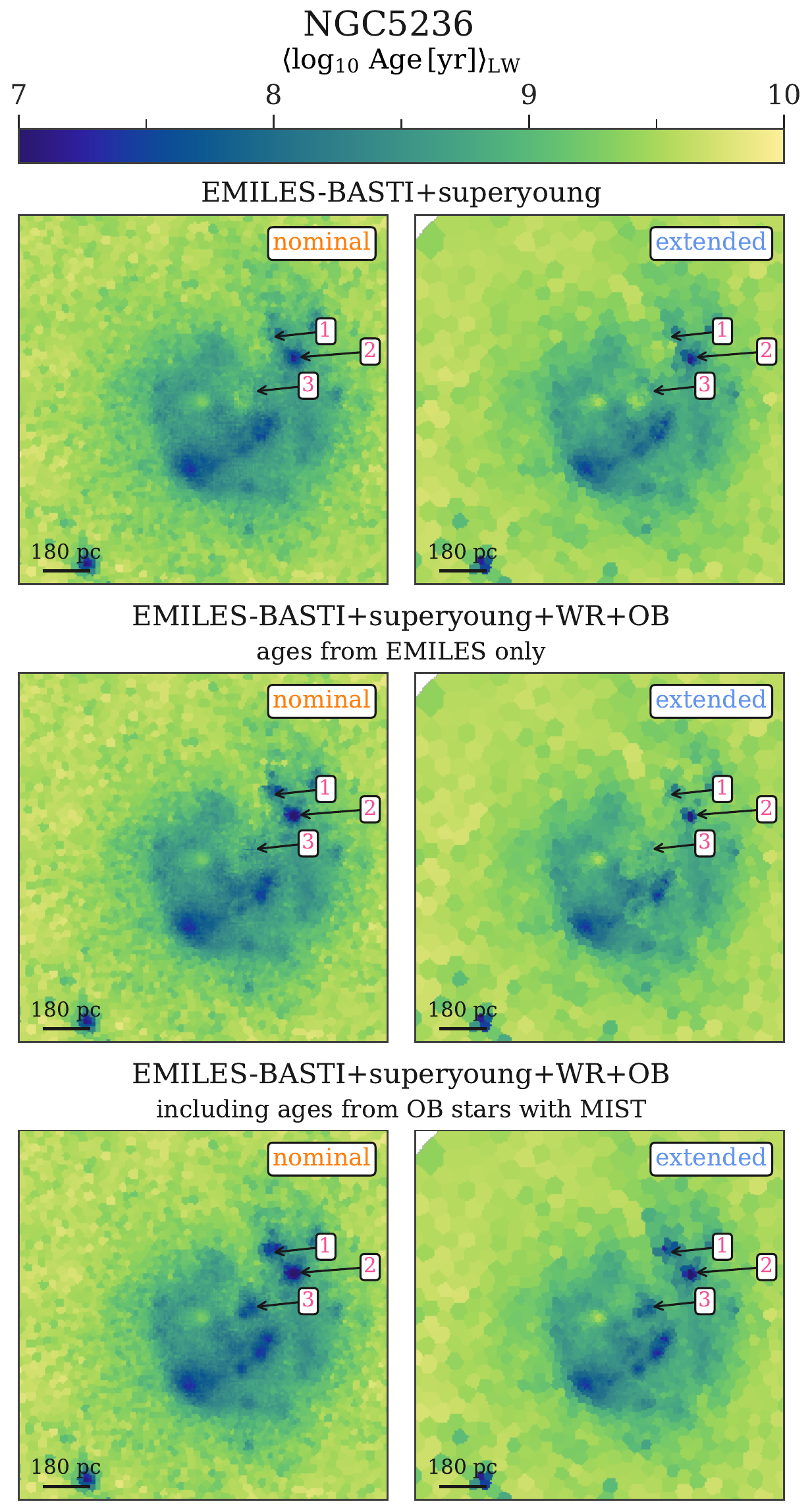}
\caption{\textit{From top to bottom}: Changes in the recovered light-weighted mean (logarithmic) age maps for fits with EMILES SSP only, including WR and OB templates, but calculating the ages only from the EMILES SSP and once also including estimates for ages of the OB stars using MIST isochrones for the nominal (\textit{left}) and extended (\textit{right}). Regions $1-3$ from Figure \ref{fig:hst} are highlighted again. It is apparent that the inclusion of the WR and OB templates does not result in unwanted biases in the recovered average age. Including the age estimates for the single OB star templates further improves the age map in sense that all star-forming regions with WR features are clearly visible with young ages (see region~3).}
\label{fig:ages}
\end{figure}

\begin{figure*}[h!]
\centering
\includegraphics[width=\textwidth]{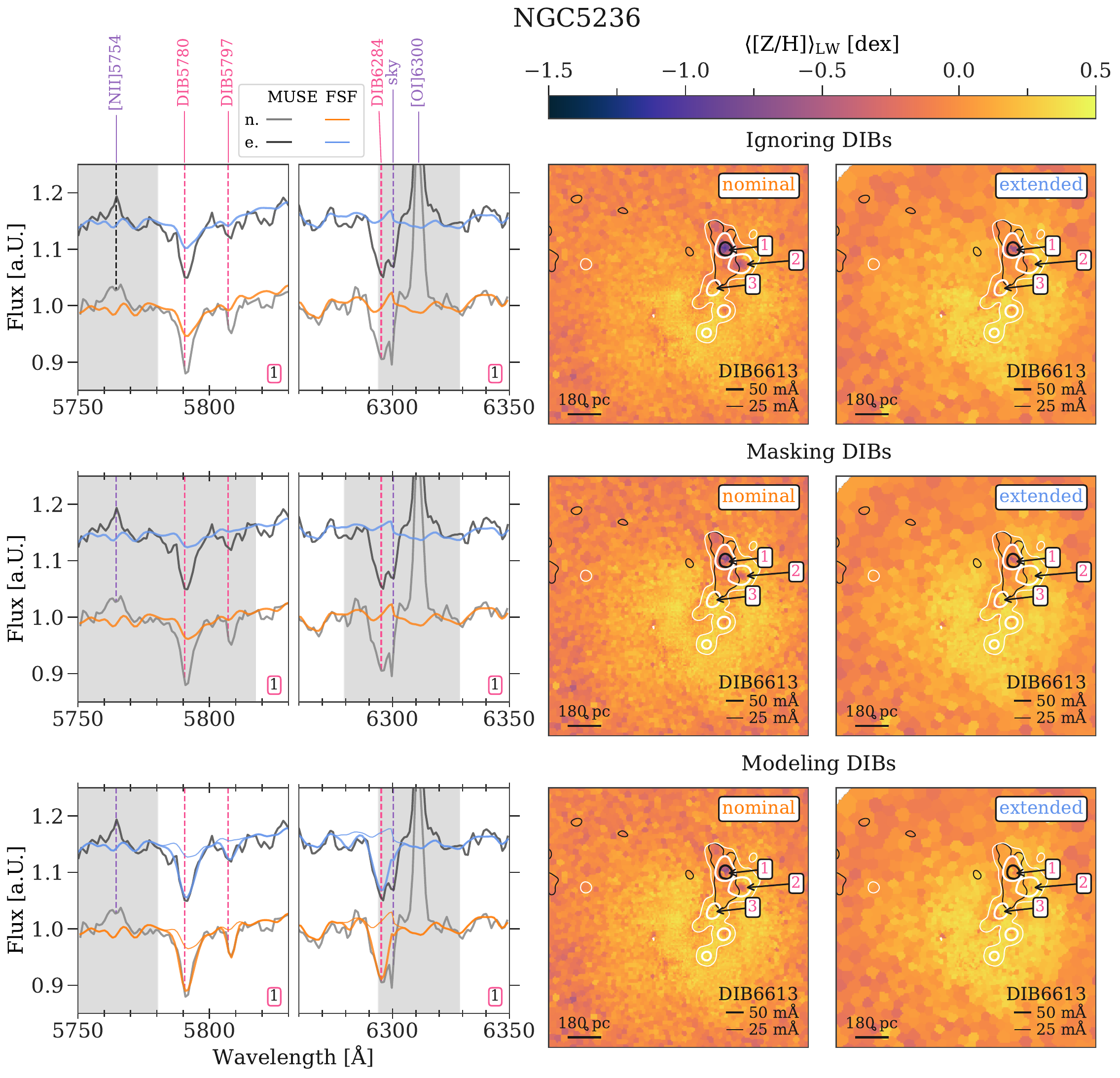}
\caption{\textit{From top to bottom}: Influence of ignoring, masking and modeling DIBs on the stellar metallicity recovery from full spectral fitting (FSF) of the central $40^{\prime\prime}$ of NGC\,5236. \textit{Left column}: The left and right panels shows zoom-ins into wavelength regions with the most prominent DIBs. The observed spectra of region~1 highlighted from Figure \ref{fig:hst} are shown in \textit{light} and \textit{dark gray} for the nominal and extended wavelength range MUSE data respectively. The corresponding spectral fits are marked in \textit{orange} and \textit{blue}. In the case of modeling the DIBs, the thin \textit{orange} and \textit{blue} lines are the fitted stellar continuum, whereas the thick lines shows the total fit including the DIBs modeled with single Gaussians. The most prominent DIBs are annotated in \textit{pink}, whereas nearby sky and galaxy emission lines are marked in \textit{purple}. Masked wavelength regions are shown in light gray bands. \textit{Right column}: The corresponding resulting light-weighted mean stellar metallicity maps for the nominal (\textit{left}) and extended (\textit{right}) data are presented. The white contours mark the equivalent widths at $0.2\,$\AA\ (\text{thin lines}) and $0.6\,$\AA\ (\text{thick lines}) for C\,{\sc iii}\,$\lambda$5696 from Figure \ref{fig:hst}. The black contours show equivalent widths at $25\,$m\AA\ (\text{thin lines}) and $50\,$m\AA\ (\text{thick lines}) for DIB\,$\lambda$6613. Its most prominent peak overlaps with region~1, for which the metallicity steadily increases when comparing fits, where the DIBs are ignored, masked and modeled respectively.}
\label{fig:dibs}
\end{figure*}

\subsubsection{What about the ages?}\label{sec:ages}

Since we supplement the EMILES SSP models with templates of single stars, we break the single stellar population assumption. This is why we consider this combination an intermediate step, until the current SSP models are updated to reproduce well the observed blue and red bump shapes simultaneously in these star forming rings \citep[see e.g.][for Antennae galaxies]{Gunawardhana20}. As a consequence, the recovered mean ages from the EMILES SSPs are inconsistent with the actual age in these regions, because the true age of the youngest populations present in the integrated spectra will likely be younger than 6\,Myr \citep[see also][]{sextl26}. Perhaps even worse, the recovered ages could become older, as the WR and OB templates account for most of the blue flux. Fortunately, we do not see such an alarming bias, as shown in Figure \ref{fig:ages}, where we compare light-weighted (logarithmic) age maps from fits with the EMILES models only and the inclusion of the WR and OB templates. Interestingly and reassuringly, fits including WR and OB templates produce ages that are younger for certain regions (e.g. 1 \& 2), but only for the nominal wavelength data. In contrast, some spots south of region~3 for the extended wavelength data appear slightly older. However, the true ages are likely still younger in all these regions. \par
Luckily, the PoWR team constructed the OB grid by sampling the MIST evolutionary tracks \citep{choi16}. This allows us to obtain age estimates for the OB stars by simply assigning each OB template that has a non-zero weight returned by pPXF to the nearest MIST\footnote{\url{https://mist.science/}} isochrone (solar metallicity and non-rotating)\footnote{Since a given star based on its stellar parameters can overlap with multiple isochrones, this approach should only be viewed as a quick first-order age estimate.}. We then combine the ``ages'' of the OB stars with the ages from the EMILES SSPs to form a new weighted average per Voronoi bin. Since we focus on the light-weighted mean, we need to calculate a ``mass-to-light'' (M/L) ratio for the OB templates. To calculate the luminosity in the V-band for the OB templates we use \texttt{pyphot}\footnote{\url{https://github.com/mfouesneau/pyphot}} \citep{Fouesneau2026}. Naturally, this is not the same as a population averaged M/L ratio, but it provides a first order estimate, as the OB stars at these young ages should anyway dominate the entire population averaged spectrum. \par 
We show the resulting age map also in Figure \ref{fig:ages}. All regions in question have become even younger, with all the star bursting clusters being starkly visible now in the age map. Especially, region~3 (and another region south of that), which was previously rather old ($\gtrsim100\,\mathrm{Myr}$), appears much younger ($\sim10\,\mathrm{Myr}$) now. If we only consider the contribution of the OB stars, their average age in regions~$1-3$ is around 3\,Myr, which is consistent with the prediction of the on-set of the WR-phase (see section \ref{sec:cem}). None of the recovered average ages for the OB stars goes beyond 10\,Myr, which gives us confidence that the inclusion of OB stellar templates yields sensible results. This is also broadly consistent with results of individual cluster ages from \citet{harris01}, who find most cluster in the center of NGC\,5236 to be between 3 to 7\,Myr old.

\subsection{Influence of DIBs on the measured metallicity}\label{sec:dibs}

It is clear from Figure \ref{fig:wrob}, that region~1 in NGC\,5236 persistently stays more metal-poor than the other regions in both the extended and nominal wavelength range even when including WR and OB templates. Contradictorily, the spectral features of the blue and red bump are fitted the best in this region after including the WR and OB star templates. Thus, there must be some other features that drive the recovery of a lower metallicity. As briefly mentioned in Section \ref{sec:dibs}, region~1 has the strongest contribution of DIB absorption in all galaxies analyzed here, which therefore warrants further investigation. \par

\begin{figure}
\centering
\includegraphics[width=\columnwidth]{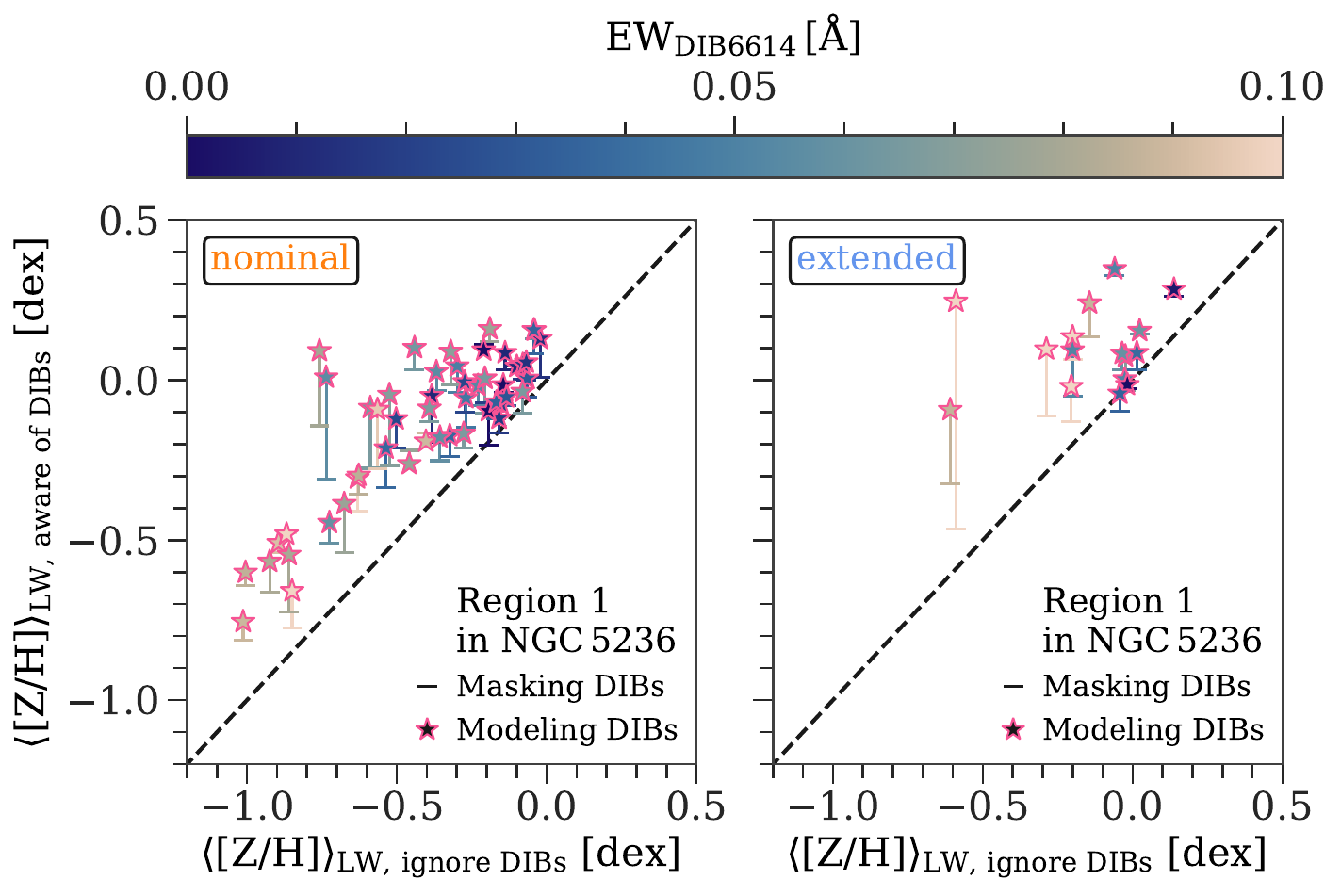}
\caption{Quantitative, successive increase of recovered light-weighted stellar metallicities for Voronoi bins within region~1 (as encompassed by the $0.6\,$\AA\ equivalent width contour of the C\,{\sc iii}\,$\lambda$5696 emission line) of NGC\,5236 when DIBs are masked (\textit{bars}) or modeled (\textit{stars}) compared to being ignored during full spectral fitting for the nominal (\textit{left}) and extended (\textit{right}) wavelength dataset. The points are colorcoded according the measured equivalent width of DIB\,$\lambda$6613. The dashed black lines shows the one-to-one relation. Bins with a stronger DIB contribution show a systematically higher recovered metallicity when the DIBs are masked or modeled.}
\label{fig:dibs2}
\end{figure}

Hence, we show in Figure \ref{fig:dibs}, the influence of ignoring, masking and modeling the DIBs during the full spectral fitting process described in Section \ref{sec:update}. We also show equivalent width contours for DIB\,$\lambda$6613, where its peak clearly overlaps with region~1. \par
Being unaware of the presence of DIBs in the observed spectrum undoubtedly yields consistently lower metallicities in region~1 but also 2, compared to masking them (which was done for Figure \ref{fig:wrob}). This is the case for the nominal and extended wavelength data alike. Modeling the DIBs as simple Gaussian during the FSF process yields good fits, even for DIB\,$\lambda$6284, which is actually half masked out due to the [O\,{\sc i}] sky residual. Their modeling raises the metallicity further, in particular in region~1. This effect is larger for the extended wavelength data. In fact, the metallicity map for this dataset now looks spatially coherent without any obvious low metallicity regions. \par
To quantify this better, we show the actual metallicity values of the Voronoi bins belonging to region~1 as encompassed by the 0.6\,\AA\ C\,{\sc iii}\,$\lambda$5696 equivalent width contour in Figure \ref{fig:dibs2}. Individual Voronoi bins that have a larger DIB\,$\lambda$6613 equivalent width ($\gtrsim0.05\,$\AA) tend to have recovered metallicities around $0.1-0.2\,\mathrm{dex}$ higher when the DIBs are masked compared to being ignored. For the extended wavelength region in particular, the three Voronoi bins with the lowest recovered metallicity in case of ignoring the DIBs, show a significant increase between roughly $0.25-0.75\,\mathrm{dex}$ in metallicity when going from masking to modeling the DIBs. This increase of metallicity between masking and modeling the DIBs is much less drastic for the nominal wavelength data, but still noticeable. \par
It may be a bit surprising, or worrying, that such a small wavelength region of tenths of \AA\ can have such an impact on the recovered stellar population properties, especially because we fit a wide wavelength range ($4800-7000\,$\AA). Since these young regions also have a significant amount of nebular emission, the stellar continuum is generally weak and hence the constraint on the stellar population present there becomes poor. Furthermore, DIB absorption features could become stronger than genuine stellar absorption, which is why they could have a significant impact on the fit, even if they are only present in a narrow wavelength range. In fact, visually the DIBs appear to be much stronger than, for example, the Mgb region for spectra in region~1 in NGC\,5236. \par
Looking back at Figure \ref{fig:dibs}, it is apparent that pPXF attempts to fit the DIBs when they are ignored. In particular, DIB,$\lambda$5780 falls within the Fe5782 index region, which is primarily sensitive to metallicity \citep[see][]{worthey94}. One might therefore expect the inferred metallicity to increase when the DIB is not accounted for, rather than decrease as we observe. However, Fe5782 is a blend of several metal lines that can become particularly strong in cool supergiants \citep{gallagher99}, limiting its usefulness as a metallicity indicator \citep[see][]{thomas03}. This may explain the opposite metallicity trend found here. Indeed, when the DIBs are masked or modeled, the fitted stellar absorption around DIB\,$\lambda$5780 becomes weaker.
Overall, the fitted stellar continua obtained by masking and modeling the DIBs are very similar, which is reassuring. Modeling the DIBs, however, provides a slightly better fit to the C\,{\sc iii}/O\,{\sc ii} absorption complex. This may contribute to the further increase in inferred metallicity, particularly when using the extended wavelength range. \par
All in all, if DIBs are present in observed spectra it is safer to at least mask them out with respect to stellar population analysis.

\begin{figure}
\centering
\includegraphics[width=\columnwidth]{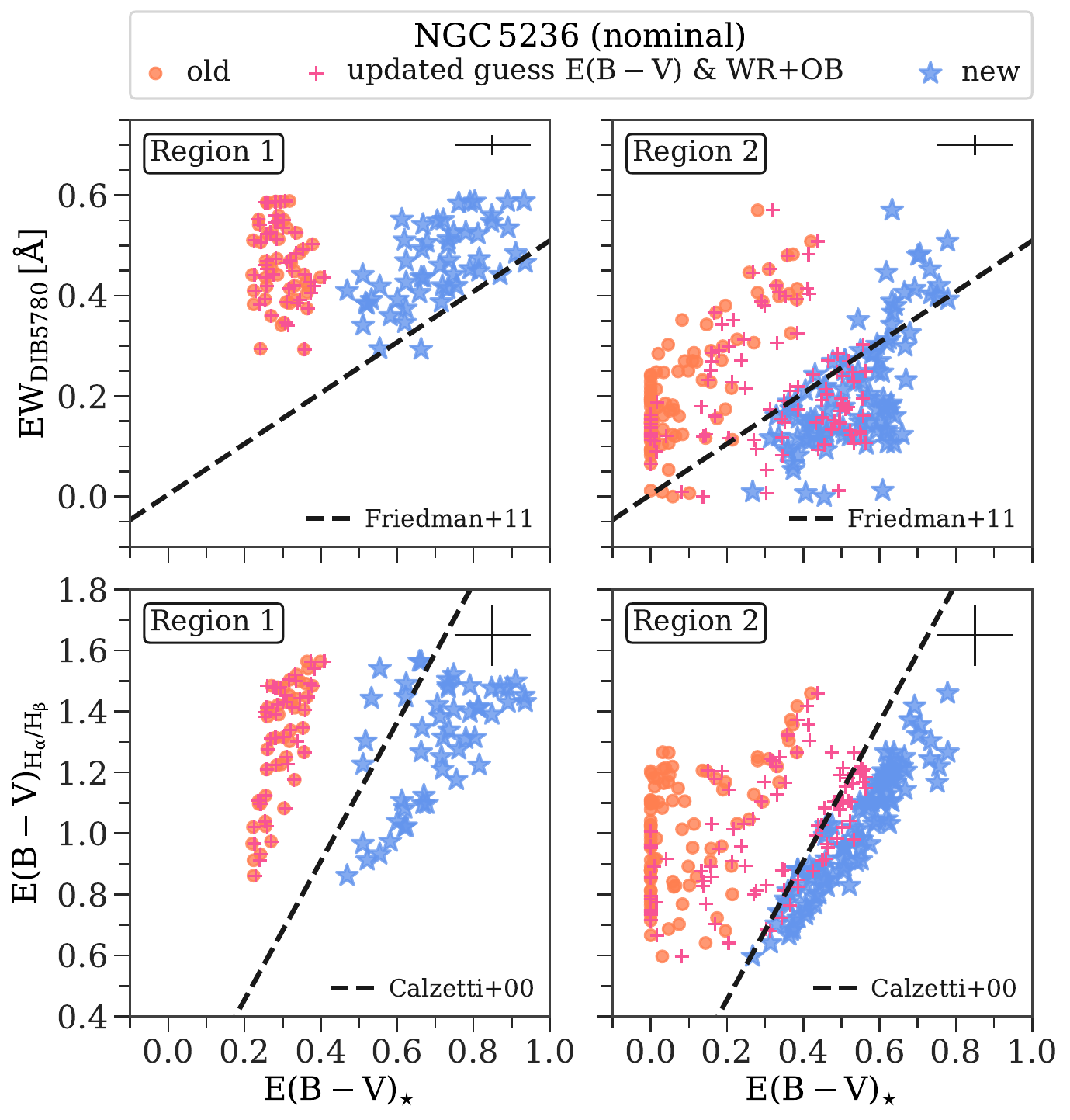}
\caption{\textit{Top row}: DIB\,$\lambda$5780 equivalent width (EW) as a function of stellar reddening $\mathrm{E(B-V)}_{\star}$ derived from full spectral fitting (FSF) procedure for region~1 (\textit{left}) and 2 (\textit{right}) in NGC\,5236 highlighted from Figure \ref{fig:hst}. The \textit{orange circles} show $\mathrm{E(B-V)}_{\star}$ values measured from the old, ``PHANGS-DAP''-like FSF procedure. \textit{Pink pluses} use the inclusion of WR and OB templates with the EMILES-BASTI+superyoung SSP models and an updated initial guess for $\mathrm{E(B-V)}_{\star}$ from the initial pPXF fit, but otherwise following the old FSF procedure. Finally, the \textit{blue stars} show reddening values derived with the new FSF routine. A representative error of 0.02\,\AA\ and 0.1 for DIB EW and color excess respectively are shown in the upper right corner. The black dashed line shows an empirical relation between DIB\,$\lambda$5780 equivalent width and $\mathrm{E(B-V)}_{\star}$ from \citet{friedman11}. \textit{Bottom row}: The same as before but now we compare measured stellar reddening values to the reddening derived from the Balmer decrement ($\mathrm{H}_{\alpha}/\mathrm{H}_{\beta}$). The black dashed line shows an empirical relation from \citet{Calzetti00}. Only the new FSF procedure produces $\mathrm{E(B-V)}_{\star}$ measurements consistent with empirical relations for $\mathrm{EW}_\mathrm{DIB5780}$ and $\mathrm{E(B-V)}_{\mathrm{H}_{\alpha}/\mathrm{H}_{\beta}}$ respectively, as well as non-zero values for all Voronoi bins.}
\label{fig:red1}
\end{figure}

\begin{figure}
\centering
\includegraphics[width=\columnwidth]{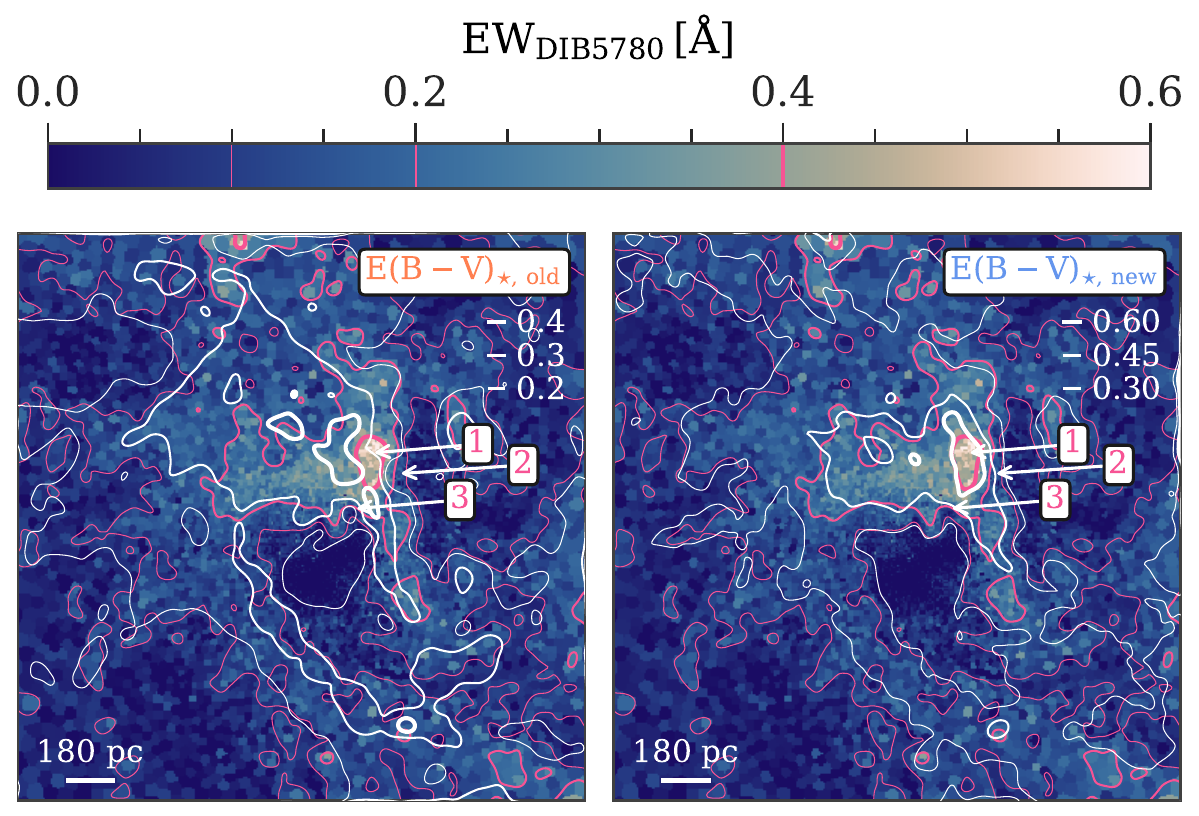}
\caption{Spatial maps of DIB\,$\lambda$5780 equivalent width (EW) for NGC\,5236. We also show its contours at 0.1, 0.2 and 0.4\,$\AA$\ in pink. The white contours show constant stellar reddening $\mathrm{E(B-V)}_{\star}$ measurements derived with the old (\textit{left}) and new (\textit{right}) full spectral fitting procedure. The exact values where the contours are drawn are displayed in the respective panels. The three regions from Figure \ref{fig:hst} are also highlighted. The new reddening measurements follow more closely the structure seen in the DIBs.}
\label{fig:red2}
\end{figure}

\subsection{A reddening more consistent with the presence of DIBs}\label{sec:red}

We could expect that the inclusion of WR and OB templates could already help to raise the $\mathrm{E(B-V)}_{\star}$ values in the WR regions, even when following the ``PHANGS-DAP''-like pPXF routine (hereafter referred to as ``old'' routine; see section \ref{sec:dap}). Unfortunately, this is not the case. We could only see a moderate improvement when providing pPXF in the fit for the reddening with an updated initial guess for $\mathrm{E(B-V)}_{\star}$ from the initial fit (see section \ref{sec:dap}). We show quantitatively show this change in the top row of Figure \ref{fig:red1} (compare orange circles and pink pluses). Some of the Voronoi bins belonging to region~2 in NGC\,5236 still show zero reddening and region~1 is still only moderately reddened without showing a positive correlation with, for example, the DIB\,$\lambda$5780 equivalent width, which we would expect according to \citet{friedman11}. Hence, we decided to opt for fixing the stellar populations when fitting for the reddening after performing an initial fit (step~2 in section \ref{sec:update}). It is crucial that this initial fit is already very good and accurately describes the stellar continuum and absorption features, which we try to ensure with step~1 in the ``new'' pPXF procedure (see section \ref{sec:update}). The $\mathrm{E(B-V)}_{\star}$ values resulting from this method produce a positive correlation with DIB\,$\lambda$5780 equivalent width in both regions 1 and 2, largely in agreement with the empirical relation from \citet{friedman11}. \par
To double check our new reddening values, we calculate a quick estimate of the reddening expected from the Balmer decrement using standard assumptions for H\,{\sc II} regions \citep[case B recombination with electron temperature and density of $10^4\,\mathrm{K}$ and $100\,\mathrm{cm}^{-3}$ respectively and a Galactic extinction law:][]{caseb,cardelli89}. For the luminosity ratio between $\mathrm{H}_{\alpha}$ and $\mathrm{H}_{\beta}$, we use continuum subtracted narrow-band (10\,\AA\ window) images created from the MUSE cube centered on the two lines respectively. This is a decent estimation for the Balmer decrement in regions 1 and 2, since the stellar absorption present there is negligible compared to the nebular emission. We display the resulting gas reddening values in the bottom row of Figure \ref{fig:red2}. It is apparent that only the ``new'' way of measuring the stellar reddening yields values in concordance with empirical expectations that relate stellar and gas reddening \citep{Calzetti00}. \par
In general, the stellar reddening map is now more spatially coherent with the structure seen in the DIBs, which we show in Figure \ref{fig:red2}. Contours of constant $\mathrm{E(B-V)}_{\star}$ follow more closely the contours of constant DIB\,$\lambda$5780 equivalent width with the new pPXF procedure compared to the old one. In particular, the regions of highest equivalent width of DIBs coincide now with the highest stellar reddening values. Although this is unlikely to be a generally valid statement, as the strength of DIBs can vary substantially with the physical conditions of the ISM \citep[see e.g.][]{vos11,bailey16}, the detection of the relatively weak DIB\,$\lambda$6613 in region~1 of NGC\,5236 suggests a comparatively large column of dust along this sightline. We therefore expect region~1 to be more strongly reddened than most of the other regions considered here. Evidently, in Figure \ref{fig:red2} region~1 is the most reddened region recovered with the new routine (as opposed to the old one). \par

%%%%%%%%%%%%%%%%%%%%%%%%%%%%%%%%%%%%%%%%%%%%%%%%%%%%%%%%%%%%%%
\section{Discussion, implications and outlooks}\label{sec:discuss}

We have demonstrated that our updated FSF routine with the addition of WR and OB models improves the recovery of metallicities, ages and stellar reddening in the star forming ring region. This was guided by the fact that the data shows signatures of WCL stars and DIBs, which generally implies metal-rich and reddened environments. We now showcase the metallicity and reddening maps for the entire sample of galaxies studied here and discuss them in the context of previous literature. We also compare the DIB scaling relations with studies from the Milky Way and address potential future science with WR stars. In this section, we entirely focus on results for the nominal wavelength coverage, since this data is available for all four galaxies in our sample.

\begin{figure*}
\centering
\includegraphics[width=\textwidth]{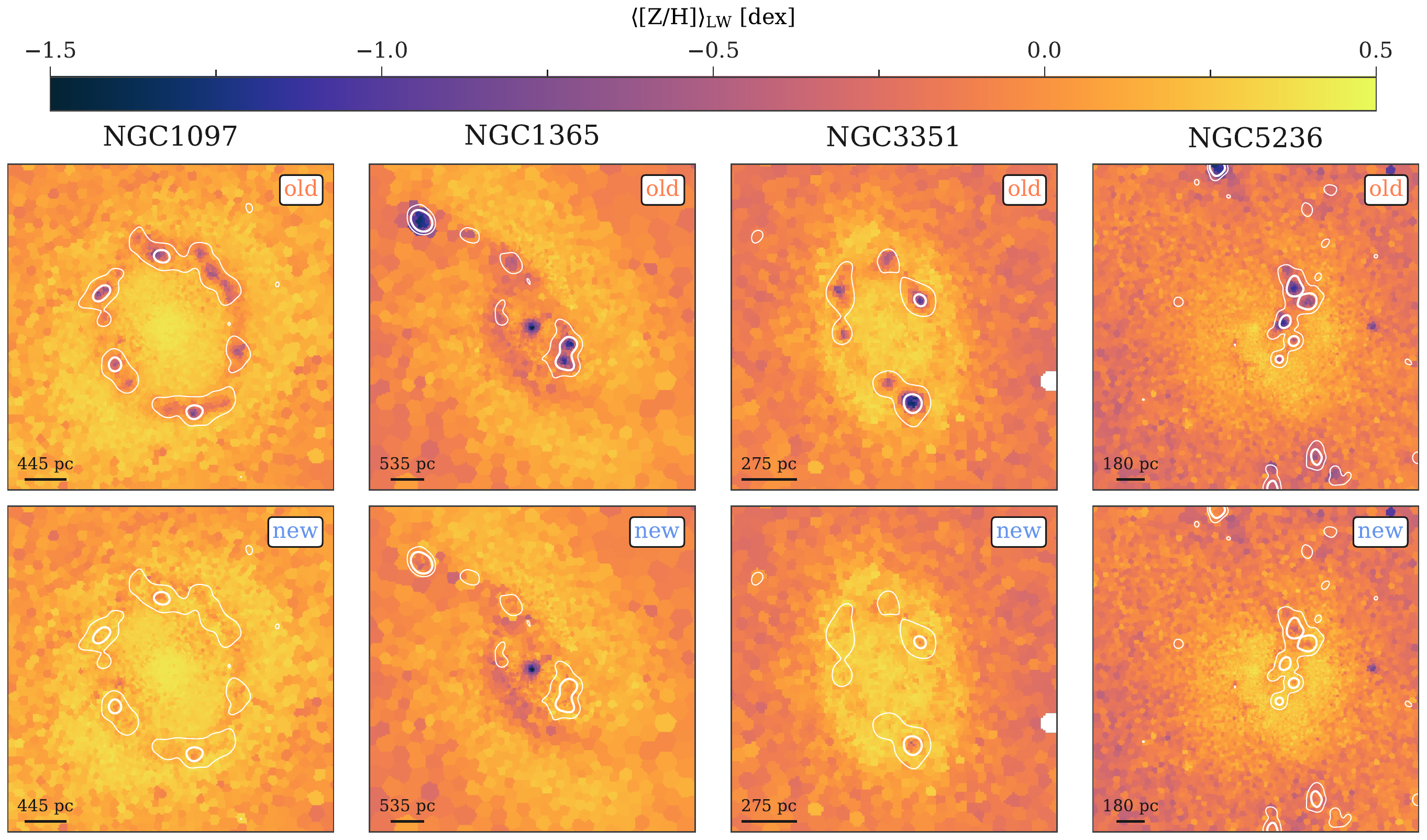}
\caption{Comparison of the light-weighted (logarithmic) stellar metallicity maps recovered with the old, ``PHANGS-DAP''-like full spectral fitting (FSF) routine (\textit{top row}) and the new, updated one (\textit{bottom row}) for NGC\,1097, NGC\,1365, NGC\,3351 and NGC\,5236 (\textit{left to right}). The white contours mark the equivalent widths at $0.2\,$\AA\ (\text{thin lines}) and $0.6\,$\AA\ (\text{thick lines}) for C\,{\sc iii}\,$\lambda$5696 from Figure \ref{fig:hst}. Virtually all extremely metal-poor regions overlap with the presence of WR stars and disappear with the new FSF procedure. The metal-poor center of NGC\,1365 should be ignored due to its AGN.}
\label{fig:mets}
\end{figure*}

\begin{figure*}
\centering
\includegraphics[width=\textwidth]{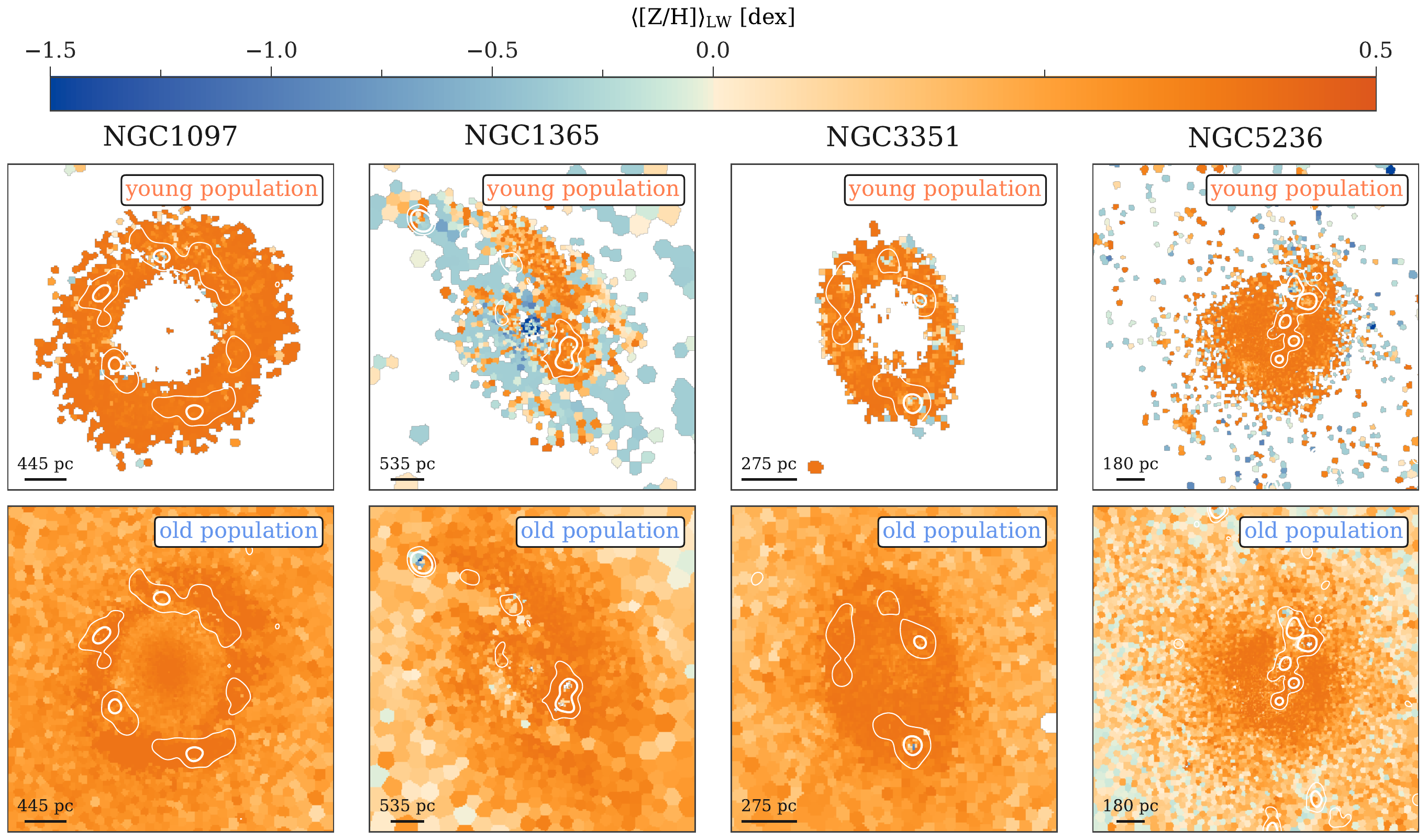}
\caption{Mass-weighted linear stellar metallicity maps for the young ($<300\,\mathrm{Myr}$; \textit{top row}) and old ($\geq300\,\mathrm{Myr}$; \textit{bottom row}) population recovered with our updated full spectral fitting routine for NGC\,1097, NGC\,1365, NGC\,3351 and NGC\,5236 (\textit{left to right}). The white contours mark the equivalent widths at $0.2\,$\AA\ (\text{thin lines}) and $0.6\,$\AA\ (\text{thick lines}) for C\,{\sc iii}\,$\lambda$5696 from Figure \ref{fig:hst}. Except for NGC\,1365, the young populations have metallicities above solar. The old populations are coherently metal-rich everywhere.}
\label{fig:yo}
\end{figure*}

\subsection{The chemical enrichment in star forming nuclear rings}\label{sec:discuss1}

In Figure \ref{fig:mets} we compare the metallicity maps derived with the ``PHANGS-DAP''-like pPXF procedure (section \ref{sec:dap}) and our updated routine (section \ref{sec:update}) for all four galaxies in our sample. The maps with the old procedure show very metal-poor ($<-1\,\mathrm{dex}$) clumps along the star forming ring of all galaxies, similar to \citet{Bittner20}, who was the first to present the stellar population properties derived from this data. All metal-poor regions along the nuclear rings are traced by broad C\,{\sc iii}\,$\lambda$5696 emission indicating the presence of WR stars. \par
With the new procedure, we see a drastic improvement in the metallicity maps, in the sense that basically all extremely metal-poor clumps disappear. This time we also include the metallicity from the weights given to the WR and OB templates when calculating the light-weighted average metallicity (as opposed to section \ref{sec:met}), which consequently leads to a slight further increase in overall metallicity in the WR regions. Still, some specific WR regions remain ``problematic'', i.e. noticeable more metal-poor than the surroundings, which highlights the difficulty in fitting these spectra. This is why we also regard our updated routine as an intermediate step towards a more complete and self-consistent approach that models WR stars simultaneously with nebular continuum and emission line models from young stars, such as \citet{gomes17,Gunawardhana20}. \par
Regardless of the WR regions, we still recognize coherent lower metallicity structures along the dust lanes, in case of NGC\,1365 and NGC\,5236, and nuclear rings, in case of NGC\,1097 and NGC\,3351. However, the absolute values are much less drastic compared to the metal-poor clumps retrieved with the former FSF procedure. They remain in the range between $-0.5-0.00\,\mathrm{dex}$ for NGC\,1365 and NGC\,5236 and $-0.25-0.00\,\mathrm{dex}$ for NGC\,1097 and NGC\,3351 respectively and are comparable to metallicities along the edge of the field-of-view (FoV). The spatial proximity of these regions to the nuclear rings, together with their similar metallicities, makes the nearby disc a more plausible source of the bar-driven inflowing gas than the outskirts of the galaxy. We find that for NGC\,1097 and NGC\,3351 the metallicity difference along the rings translates roughly into a dilution of $0.2\,\mathrm{dex}$ in mass-weighted linear metallicity, which is much more achievable with an inflow scenario \citep{bustamante18}. Nonetheless, we remain cautious in attributing these metal-poor structures solely to the inflow of less enriched gas. Since the bars in these galaxies are between $2-6\,\mathrm{Gyr}$ old \citep{camila25}, we would expect that there was enough time for subsequent chemical enrichment and mixing \citep{friedli94,martel13}. Furthermore, for NGC\,1365 and NGC\,5236 the lower metallicities structures are along the dust lanes, where the star formation rates should generally be lower than in the nuclear ring. In fact, previous studies of both galaxies have revealed a pronounced asymmetry in star formation activity along the two bar-driven gas streams feeding their nuclear rings. In particular, there is little evidence of ongoing massive star formation along the southern gas stream in either galaxy, despite the presence of substantial amounts of molecular gas \citep{harada19,schinnerer23}. While the comparatively low star formation activity along the dust lanes may limit local chemical enrichment of the inflowing gas, it also raises the question of whether sufficient star formation occurs in situ to account for the observed metal-poor stellar populations. \par
As mentioned before these regions are strongly affected by nebular emission, which we expect to have an effect also on the continuum. Thus, to definitely answer whether the inflow of metal-poor gas causes a dilution in these star forming rings, we require a simultaneous modeling of the stars and gas, as well as a comprehensive comparison to gas-phase metallicity measurements, which is beyond the scope of this paper. \par
Following \citet{sextl26}, we show the \emph{mass-weighted linear} mean metallicity maps separately for the young ($<300\,\mathrm{Myr}$) and old ($\geq300\,\mathrm{Myr}$) population in Figure \ref{fig:yo} for the new procedure. Metallicities for the young population are only displayed when their fractional light weight exceeds 0.2. We see that both the young \emph{and} old population are metal-rich (except in NGC\,1365), in contrast to \citet{sextl26}. We argue that the spatial coherence of metallicities in the ``old'' population is more compelling, as there is no obvious physical reason for this population to be metal-poor exclusively in the highly localized regions hosting WR stars. While recent star formation occurs in a clumpy manner and may precede the chemical homogenization of recently accreted gas with the pre-existing ISM, the orbital periods of the nuclear rings in all for galaxies are comparatively short ($\sim4-30\,\mathrm{Myr}$; \citealp[NGC\,1097:][]{sandstrom10}, \citealp[NGC\,1365:][]{fazeli19}, \citealp[NGC\,3351:][]{leaman19,sun24}, \citealp[NGC\,5236:][]{callanan21}). The older stellar populations have thus completed numerous orbits since their formation, allowing initially localized metallicity variations to be smoothed out through orbital phase mixing. \par
Still, also here we can identify some WR regions that remain metal-poorer as artifacts. We emphasize that we deem none of these regions truly metal-poor, i.e. below solar. Nonetheless, it is reassuring that we are able to recover metallicities of the old population that are spatially consistent with the surrounding WR-free regions, which was not the case for the old FSF procedure\footnote{For the previous pPXF routine, the metallicity maps for the young population, and partially also for the old population, would show very low metallicities.}. \par
NGC\,1365 is evidently an outlier in Figure \ref{fig:yo}. The young population is $-0.25\,\mathrm{dex}$ inside the dust lane but super solar outside of it. A similar structure is visible for the old population, which is around solar along the dust lane and thus slightly more metal-poor than the super solar surroundings. We find that by including the full age and metallicity grid covered by the EMILES-BASTI(+superyoung) models, this bias lessens as shown in Figure \ref{fig:yo2} in Appendix \ref{appendix:amr}. The full grid includes 59 ages from 0.006 to 13.5\,Gyr and all 12 metallicities from $-2.5-0.4\,\mathrm{dex}$, as opposed to the 16 ages and 7 metallicities used throughout this study (see section \ref{sec:dap})\footnote{The only reason why we did not use the full EMILES SSP grid for the main results in this study is that we wanted to stay comparable to \citet{emsellem22}. We explicitly checked that including the full metallicity range of EMILES SSP models in conjunction with the WR and OB templates does not bring back the young and metal-poor regions we saw with the previous pPXF set-up.}. The metal-poor metallicities of the young population largely disappear along the dust lanes and the metallicity of the old population increases in Figure \ref{fig:yo2}. Nevertheless, the total light-weighted logarithmic mean metallicity remains noticeably metal-poorer along the dust lane as when including the full range of age and metallicities of the EMILES models. We find similar results for NGC\,5236. It is entirely plausible that dust affects the inferred metallicities, either because the most metal-rich populations are located behind dust lanes and are therefore more strongly attenuated, or because variations in the dust distribution and/or properties introduce systematic biases into the metallicity measurements. Similarly, the GECKOS survey \citep{jesse24,amelia25} finds lower metallicities along the dust lanes in their edge-on galaxies. Peculiarly, in GECKOS the metallicities are correlated with a systematically lower stellar velocity dispersion, for which we find the opposite in these more face-on galaxies. \par
\begin{figure*}
\centering
\includegraphics[width=\textwidth]{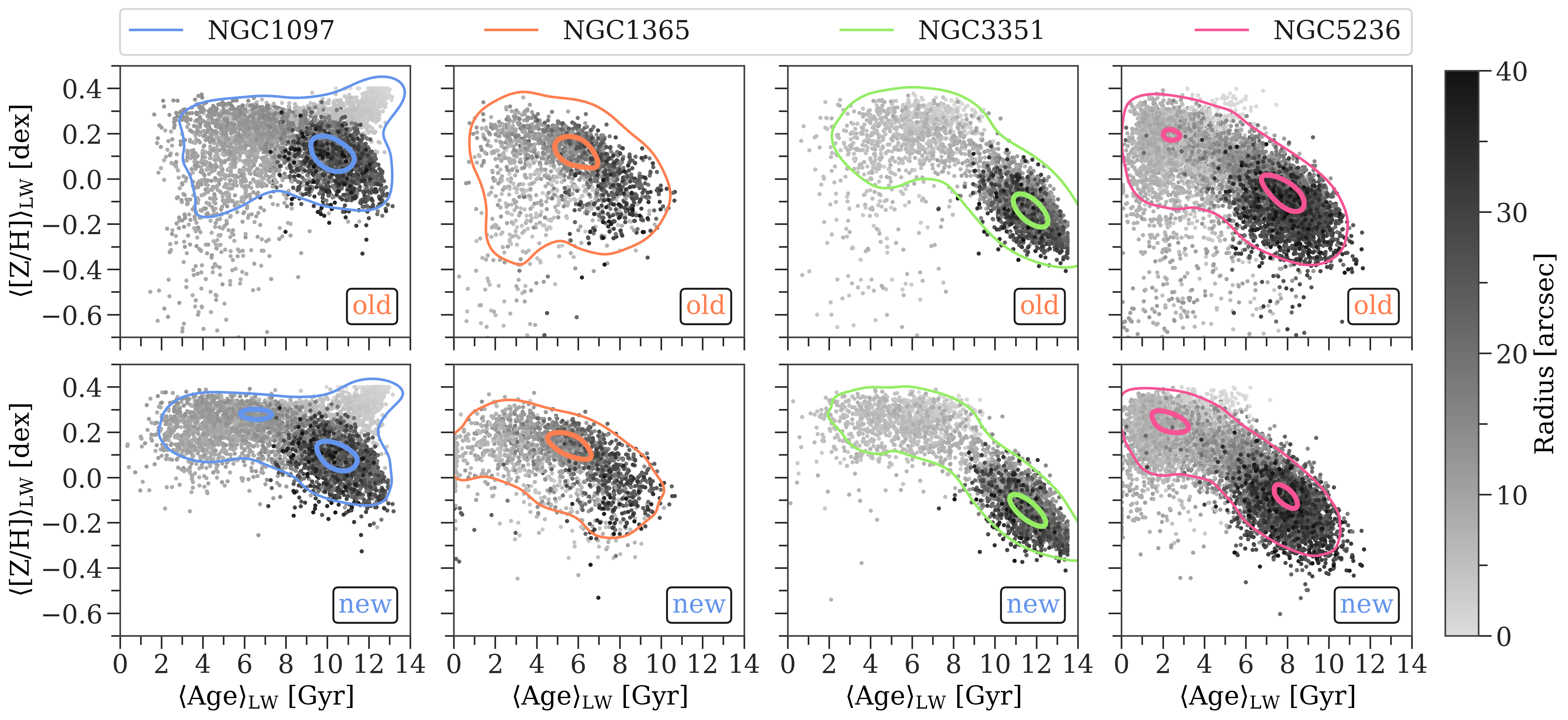}
\caption{Age-metallicity distribution for individual Voronoi bins over the whole MUSE field-of-view for NGC\,1097, NGC\,1365, NGC\,3351 and NGC\,5236 (\textit{left to right}) recovered with previous ``PHANGS-DAP''-like (\textit{top row}) and our updated full spectral fitting (FSF) routine (\textit{bottom row}). The points are color-coded according to the distance from the galaxy center. We also show contours encompassing $10\%$ and $90\%$ of all points. Points within the central $3^{\prime\prime}$ of NGC\,1365 are not shown due to AGN contamination. The updated FSF routine does not recover the scatter towards low average metallicities at the youngest ages that are clearly outliers from the average trend. Galaxy-to-galaxy variations are apparent reflecting different enrichment and assembly histories. This plot should not be interpreted as a single chemical evolution track since each point probes a distinct region in these galaxies.}
\label{fig:agemet}
\end{figure*}
In Figure \ref{fig:agemet} we compare the age-metallicity distributions for the individual Voronoi bins from the whole MUSE FoV in all four galaxies derived with the old ``PHANGS-DAP''-like and our updated pPXF routine in the top and bottom row respectively. For NGC\,1365, we do not show Voronoi bins in the central $3^{\prime\prime}$ due to the AGN contribution. It is clear that our updated routine provides more consistent age-metallicity distributions in all four galaxies. The large scatter towards low metallicities at the youngest ages, which clearly deviates from the mean trend, is basically absent now. Our method therefore provides a solution for semi-empirical SSP models to be able to return sensible metallicity measurements for star forming regions that are affected by WR stars. In particular, the spread of stellar metallicities (5th--95th percentile) with our updated pPXF routine ranges between $0.4-0.6\,\mathrm{dex}$ for all four galaxies, which is now in agreement with the spread in gas-phase metallicities from \citet{goncalves26}. \par
However, our age-metallicity distributions retrieved with semi-empirical SSP models augmented by theoretical models for WR and OB stars allow for a different interpretation compared to the distributions recovered with pure theoretical models from \citet{goncalves26}. They find two components in the age-metallicity distributions, where the average metallicity of the youngest populations is lower on average by at most $0.25\,\mathrm{dex}$ compared to the older population, which still allows for the inflow scenario to be plausible. In contrast, we find that the youngest populations are on average more metal-rich than the oldest populations. However, if we use the same theoretical SSP models that include WR stars (i.e. STARBURST99 and HR-pyPopStar), we reproduce similar age-metallicity trends for NGC\,5236 (see Appendix \ref{appendix:models}) as \citet{goncalves26}. This raises the question, which trend is indeed happening in these galaxies and whether the gas inflow has really diluted the stellar metallicties. Since the theoretical SSP are not able to fit well the blue and red bump of the WR regions (see Appendix \ref{appendix:models}), it is unclear whether this could bias the metallicity recovery in any way. \par 
Regardless of the actual physical processes taking place, we caution that Figure \ref{fig:agemet} should not be interpreted as a coherent chemical evolution track, since we are probing different regions in the galaxy. For this, we would need to examine the age-metallicity distribution returned by pPXF separately for each Voronoi bin, which is beyond the scope of this paper. \par 
Still, we identify some interesting galaxy-to-galaxy variations in Figure \ref{fig:agemet}. NGC\,1365 does not have average ages older than 10\,Gyr, in contrast to the rest of the galaxies in our sample. Consequently, it remains more metal-poor on average. NGC\,3351 is quenched in the outskirts of the MUSE FoV, except in the nuclear ring, where it continues to form stars. NGC\,1097 underwent the most rapid chemical enrichment, in the sense that it has on average the oldest stars, which are also on average more metal-rich than the other galaxies. Especially its center is the oldest and most metal-rich region, which is noticeable as a bifurcation in the metallicities at old ages between 10 and 12\,Gyr. We note that this is not a contradiction, but more a reflection that galaxy centers are able to enrich very fast \citep[e.g.][]{gonzalez15,boecker23}. NGC\,5236, shows a similar behavior for its center, but the absolute average age is younger, around $6-8\,\mathrm{Gyr}$. On the other hand, it is perhaps more striking that all galaxies except NGC\,1097, seem to show delayed chemical enrichment in their very centers. However, to make quantitative statements about their actual chemical enrichment, we would need not examine the star formation histories of each individual Voronoi. \par
We also checked here the influence of expanding to the full age-metallicity grid of the EMILES SSP models, which we show in Figure \ref{fig:agemet3} in Appendix \ref{appendix:amr}. Even though this indeed slightly alters the absolute age and metallicity values, it does not change the overall trend or the galaxy-to-galaxy variations and thus physical interpretation of their chemical enrichment. In particular for NGC\,3351, we see in Figure \ref{fig:agemet}, that the oldest ages saturate to the boundary of 13.5\,Gyr, which goes away when including the full grid due to the inclusion of lower metallicity SSP models. In general, the expansion to the full metallicity grid covered by the EMILES models, does not reintroduce very low metallicities ($\ll-1\,\mathrm{dex}$)  in the WR regions, which confirms the robustness of our results once WR and OB star templates are properly accounted for in the integrated spectrum.\par

\begin{figure*}
\centering
\includegraphics[width=\textwidth]{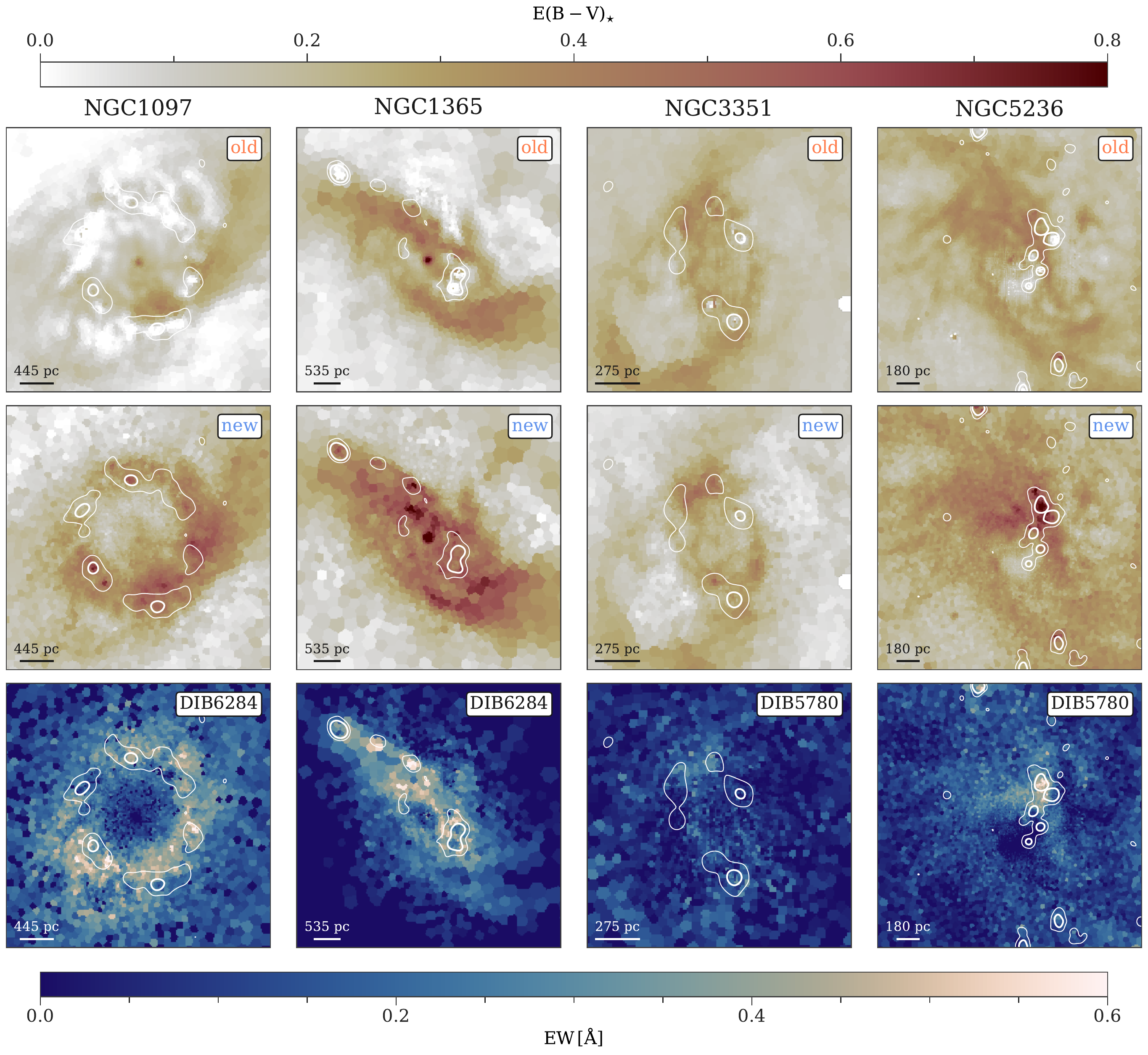}
\caption{Comparison of the reddening $\mathrm{E(B-V)}_{\star}$ maps recovered with the old, ``PHANGS-DAP''-like full spectral fitting (FSF) routine (\textit{top row}) and the new, updated one (\textit{middle row}) for NGC\,1097, NGC\,1365, NGC\,3351 and NGC\,5236 (\textit{left to right}). We also show the maps of measured DIB equivalent widths (\textit{bottom row}), which correspond to DIB\,$\lambda$6284 for NGC\,1097 and NGC\,1365 and DIB\,$\lambda$5780 for NGC\,3351 and NGC\,5236. The white contours mark the equivalent widths at $0.2\,$\AA\ (\text{thin lines}) and $0.6\,$\AA\ (\text{thick lines}) for C\,{\sc iii}\,$\lambda$5696 from Figure \ref{fig:hst}. Our new way of measuring the stellar reddening completely alleviates the low extinction hot spots and produces similar structures seen in the DIBs.}
\label{fig:reds}
\end{figure*}

All in all, we find that the stellar population properties recovered with our updated pPXF routine are consistent with expectations of chemical enrichment in massive, barred spiral galaxies with nuclear star forming rings.

\begin{figure*}
\centering
\includegraphics[width=\textwidth]{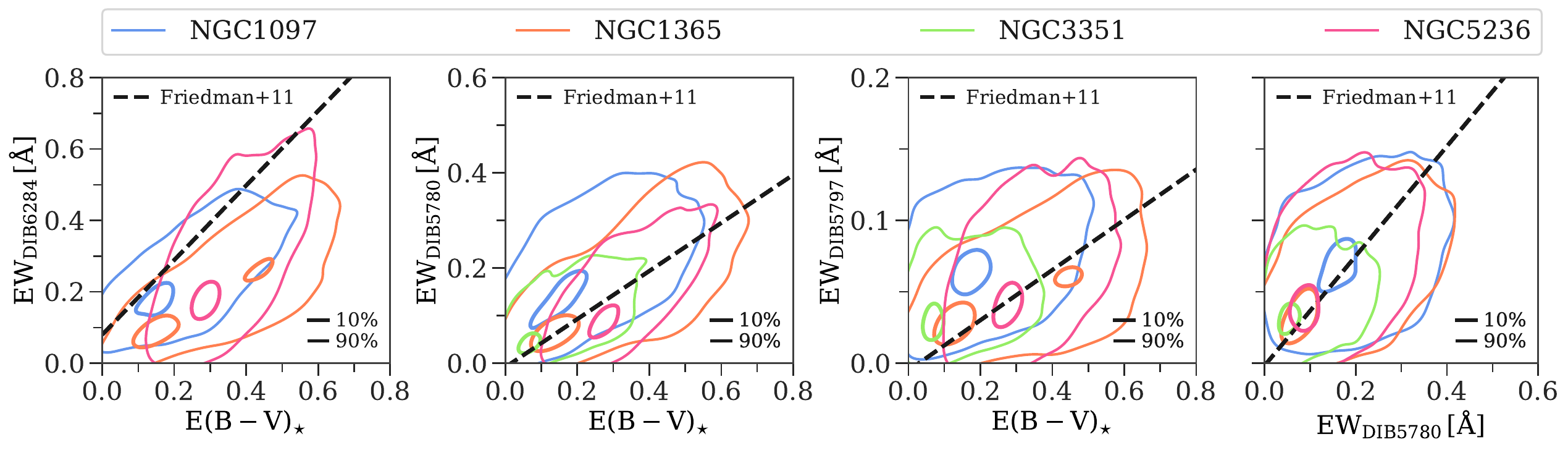}
\caption{DIB correlations for NGC\,1097, NGC\,1365, NGC\,3351 and NGC\,5236 (see legend for corresponding colours). \textit{From left to right}: Equivalent widths for DIB\,$\lambda$6284, DIB\,$\lambda$5780 and DIB\,$\lambda$5797 versus $\mathrm{E(B-V)}_{\star}$. The rightmost panel shows the correlation between the  DIB\,$\lambda$5780 ($\sigma$-type) and DIB\,$\lambda$5797 ($\zeta$-type). The contours encompass $10\%$ and $90\%$ of all points in the MUSE field-of-view with $\mathrm{SNR}\geq10$ for DIB\,$\lambda$5780 and DIB\,$\lambda$6284 and $\mathrm{SNR}\geq5$ for DIB\,$\lambda$5797. There is no DIB\,$\lambda$6284 measurement for NGC\,3351 due to the [O\,{\sc i}] sky residual falling into the same wavelength. The DIBs in these galaxies follow mostly the relations measured for the MW \citep{friedman11}, but we observe galaxy-to-galaxy variations emphasizing the possible dependence on other properties of the ISM.}
\label{fig:dibs3}
\end{figure*}

\begin{table}
\centering
\caption{Linear fits between DIB equivalent widths and $\mathrm{E(B-V)}$
and corresponding correlation coefficients.}
\label{tab:dib_correlations}
\setlength{\tabcolsep}{3pt}
\begin{tabular}{lcccc}
\hline\hline
DIB & $a$ & $b$ & $r$ & $\rho$ \\
$[$\AA$]$ & [\AA\,mag$^{-1}$] & [\AA] & & \\
\hline
\multicolumn{5}{c}{NGC\,1097} \\
6284 & $1.185\pm0.020$ & $-0.033\pm0.005$ & 0.65 & 0.68 \\
5780 & $1.097\pm0.027$ & $-0.061\pm0.007$ & 0.60 & 0.60 \\
5797 & $0.316\pm0.007$ & $ 0.003\pm0.002$ & 0.33 & 0.41 \\
5780/5797 & -- & -- & 0.31 & 0.35 \\
\hline
\multicolumn{5}{c}{NGC\,1365} \\
6284 & $0.976\pm0.022$ & $-0.122\pm0.008$ & 0.77 & 0.75 \\
5780 & $0.762\pm0.018$ & $-0.082\pm0.006$ & 0.75 & 0.73 \\
5797 & $0.175\pm0.005$ & $-0.003\pm0.002$ & 0.57 & 0.58 \\
5780/5797 & -- & -- & 0.53 & 0.54 \\
\hline
\multicolumn{5}{c}{NGC\,3351} \\
5780 & $0.877\pm0.024$ & $-0.041\pm0.004$ & 0.62 & 0.65 \\
5797 & $0.306\pm0.012$ & $-0.003\pm0.002$ & 0.32 & 0.34 \\
5780/5797 & -- & -- & 0.32 & 0.33 \\
\hline
\multicolumn{5}{c}{NGC\,5236} \\
6284 & $2.045\pm0.033$ & $-0.431\pm0.012$ & 0.62 & 0.68 \\
5780 & $1.041\pm0.012$ & $-0.196\pm0.004$ & 0.66 & 0.74 \\
5797 & $0.478\pm0.009$ & $-0.093\pm0.003$ & 0.42 & 0.51 \\
5780/5797 & -- & -- & 0.41 & 0.51 \\
\hline
\end{tabular}
\tablefoot{
The coefficients $a$ and $b$ denote the slope and intercept
of the linear relation $\mathrm{EW}_{\mathrm{DIB}}=a\,\mathrm{E(B-V)}+b$,
respectively. The Pearson and Spearman correlation coefficients
are denoted by $r$ and $\rho$, respectively.
The rows labelled 5780/5797 report the correlation coefficients
between the equivalent widths of the two DIBs.
}
\end{table}

\subsection{Dust and diffuse interstellar bands in external galaxies}\label{sec:discuss2}

Our new method yields reddening maps for all four galaxies that are quite different from the ``PHANGS-DAP''-like routine, as shown in Figure \ref{fig:reds}. Especially the spatial structure for the star forming ring of NGC\,1097 significantly. In general, the recovered $\mathrm{E(B-V)}_{\star}$ values increase for all galaxies by $\sim0.1$ on average. However, for NGC\,3351 the derived reddening is noticeably smaller outside the dust lanes, which leads to a mean decrease of around 0.05. All new reddening maps look perhaps more noisy than the old ones, but it is evident that the spatial coherence follows better the structures traced by the detection of DIBs, which we also show in Figure \ref{fig:reds}. Most importantly though, our new method alleviates the unphysical $\mathrm{E(B-V)}_{\star}=0$ solutions, which occur mainly in the WR regions with the old method \citep[see also][]{emsellem22}. We qualitatively crosschecked our new $\mathrm{E(B-V)}_{\star}$ values in the WR regions with studies based on full spectral energy distribution (SED) fitting using HST and JWST data (\citealp[NGC\,1097:][]{Pierto19}; \citealp[NGC\,1365:][]{whitemore23,hannon26}; \citealp[NGC\,3351:][]{calzetti21}; \citealp[NGC\,5236:][]{deshmukh24}). All of these studies generally find non-zero $\mathrm{E(B-V)}_{\star}$ values for these regions. For NGC\,3351, we explicitly compare our $\mathrm{E(B-V)}_{\star}$ values to \citet{calzetti21} since they provide results for the entire star forming ring. Our $\mathrm{E(B-V)}_{\star}$ values with the updated pPXF routine agree to within 0.2. Still, a more rigorous comparison to, for example, individual cluster catalogues \citep{thilker25} would be interesting, but beyond the scope of this paper. \par
Our new reddening maps are strongly guided by the detection of DIBs in these galaxies. Due to their faintness, most studies focus on DIBs within the Milky Way (MW) or our Local Group neighbours \citep[e.g.]{snow06, cordiner14,gaiaDIB,buder25}, mainly using individual stars as sightlines. Thus, detections outside the Local Group are still scarce \citep{monrealibero15,monrealibero18,vanerp25}. However, a recent study by \citet{mangadib} characterized DIB\,$\lambda$5780 in around 150 galaxies from the MANGA \citep{bundy15} survey finding that this DIB is preferentially detected in low inclination galaxies and occurs in more metal-rich environments with intermediate star formation rates. \par
The advantage of the sensitivity of MUSE is that we can make detailed spatially resolved maps of DIBs like in Figure \ref{fig:reds}, and correlate them with other local properties. Thus, we show for all four galaxies in Figure \ref{fig:dibs3} the correlation of DIB\,$\lambda$5780, DIB\,$\lambda$6284 and DIB\,$\lambda$5797 with our new $\mathrm{E(B-V)}_{\star}$ values as well as the DIB-DIB correlation between DIB\,$\lambda$5780 and DIB\,$\lambda$5797, the archetypes of the $\sigma$- and $\zeta$-family respectively. We exclude DIB measurements for $\mathrm{SNR}<10$ for DIB\,$\lambda$5780 and DIB\,$\lambda$6284 and $\mathrm{SNR}<5$ for DIB\,$\lambda$5797. In NGC\,3351 the measurement of DIB\,$\lambda$6284 was not possible due to sky residuals falling exactly in that wavelength. We also compare our DIB measurements in Figure \ref{fig:dibs3} to the results by \citet{friedman11}, who studied, among others, correlations between the color excess and the equivalent widths of eight different DIBs using MW stars. We note that their results are based on high resolution spectra ($\mathrm{R}\sim40000$), whereas MUSE has $\mathrm{R}\sim3000$. \par
Generally, the DIBs follow the relations derived for the Milky Way. In particular, the relation of $\mathrm{E(B-V)}_{\star}$ and DIB\,$\lambda$5780 is very similar to the MW one for all four galaxies. Nonetheless, the scatter in measured equivalent width is large, especially for DIB\,$\lambda$5797. In Table \ref{tab:dib_correlations}, we present results from linear fits between DIB equivalent widths and $\mathrm{(E(B-V))}$ and correlation coefficients. The latter are significantly lower than for the Milky Way \citep[see][]{friedman11}, which reflects the fact that we are probing all sightlines including the ones, where DIBs are properly only poorly constrained. Thus, these values should only be taken as a first-order comparison for other studies. \par
Still, we notice larger offsets and changes in the slope for the DIB\,$\lambda$6284 correlation with reddening in NGC\,1365 and NGC\,5236, which could point towards additional dependencies on other characteristics of the ISM \citep[see also][]{monrealibero18} and possibly to real galaxy-to-galaxy variations. Remarkably, the correlation between DIB\,$\lambda$5780 and DIB\,$\lambda$5797 lies spot-on to the one derived by \citet{friedman11} for all galaxies. Since the ratio of these two DIBs is particularly sensitive to the conditions of the ISM and molecular gas fraction \citep{vos11,lan15,fan22}, it would be interesting to explore this further and compare to CO data, from, for example, ALMA \citep[e.g.][]{leroy21}. Another interesting comparison would be to dust and PAH (polycyclic aromatic carbohydrates) emission using data from Spitzer and JWST \citep{querejeta15,chastenet23,leroy23,sandstrom23}. We plan a more systematic study focused on DIBs for all galaxies from the TIMER survey in the future.

\begin{figure*}
\centering
\includegraphics[width=0.7\textwidth]{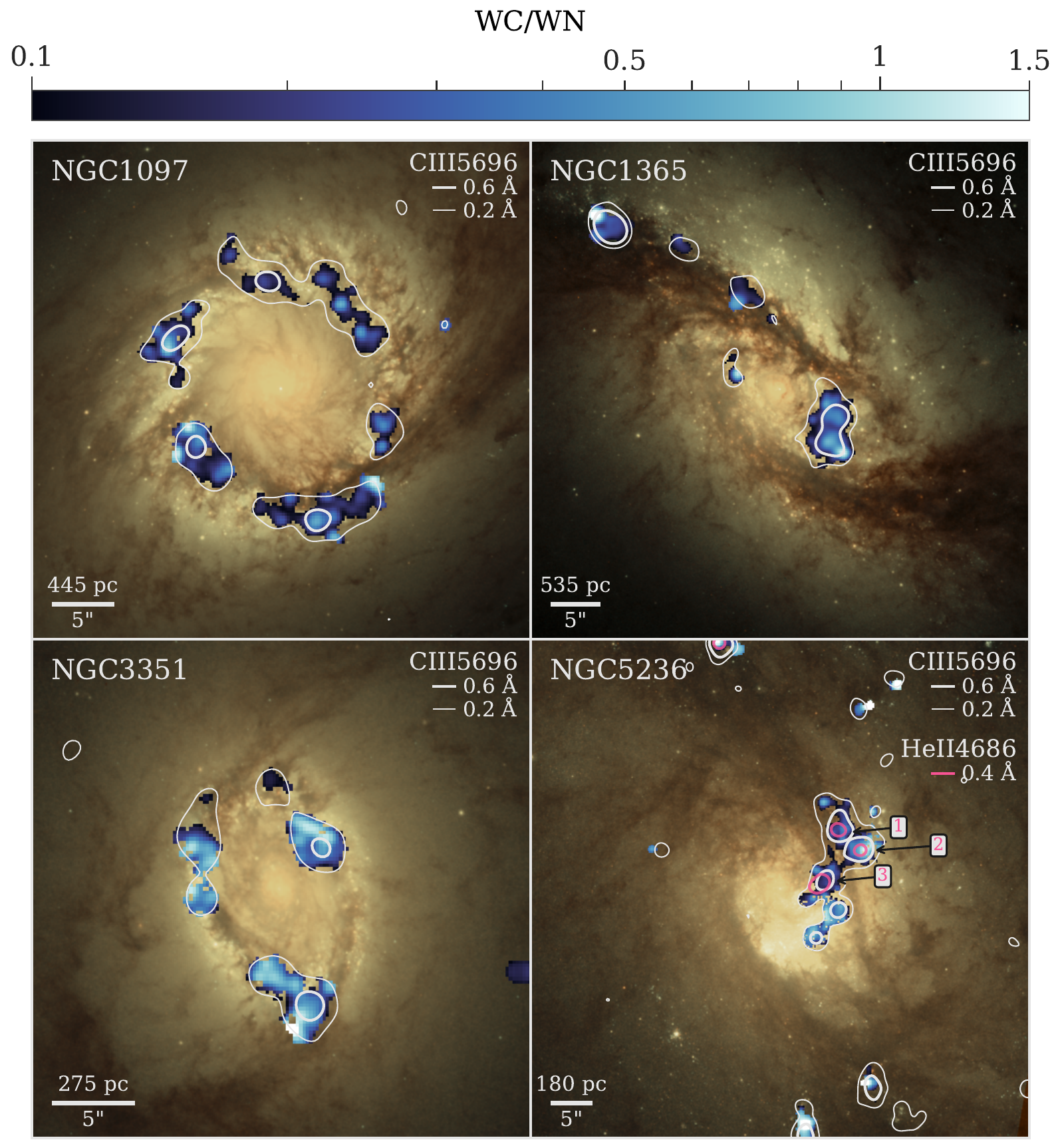}
\caption{Spatially resolved WC/WN ratios in the star forming rings of NGC\,1097, NGC\,1365, NGC\,3351 and NGC\,5236 derived with our updated full spectral fitting routine. The results were smoothed with a 1.5 pixel-wide Gaussian. The white contours mark the equivalent widths at $0.2\,$\AA\ (\text{thin lines}) and $0.6\,$\AA\ (\text{thick lines}) for C\,{\sc iii}\,$\lambda$5696 from Figure \ref{fig:hst}. For NGC\,5236 we also show He\,{\sc ii}\,$\lambda$4686 emission at an equivalent width of $0.4\,$\AA\ with \textit{pink} contours measured from the MUSE data with extended wavelength coverage. We caution the reader that these are somewhat more first-order, quantitative results. Still we see that for region~3 in NGC\,5236, for example, the WC/WN ratio is lower compared to region~2, in agreement with detection of prominent N\,{\sc iii}\,$\lambda\lambda$4634,\,4641\/,42 emission in region~3.}
\label{fig:wcwn}
\end{figure*}

\subsection{The constraining potential of WR stars}\label{sec:discuss3}

Since WR stars are probing the high-mass end of star formation, their detection enables many interesting science cases. This includes, for example, the slope of the high-mass end of the initial mass function (IMF) \citep[e.g.][]{fernandes04,liang21} and stellar feedback processes \citep{sokal16,ramachandran18,dellabruna22}. Naturally, all of these are actively studied, but given the wealth of MUSE archival data, the measurements of WR stars across many different galaxies in a spatially resolved manner will allow for a direct coupling of these sources with many, still uncertain, processes of star formation in a systematic way \citep[see also][for CALIFA and MANGA]{miralles16,liang20}. While information about the ionized gas is directly measurable from the MUSE data itself, neutral and molecular gas as well as dust properties can be derived from an abundance of auxiliary data available for many nearby sources (see e.g. PHANGS survey\footnote{\url{https://sites.google.com/view/phangs/home}}). A complete picture of the different phases of the ISM is crucial to connect the influence of WR stars to the total energy budget that drives stellar feedback and shapes the baryonic cycle of galaxies \citep[see e.g.][]{leaman19,mcleod26}. \par
Apart from nearby galaxies, WR stars become of increasing importance for the high redshift Universe as uncovered with JWST. For example, the winds of WR stars are able to rapidly chemically enrich their surroundings \citep{pruijt26}. Since we expect almost exclusively nitrogen-rich WR stars to be present at low metallicities, this makes them promising candidates for explaining the enhanced N/O abundances recently observed in high-redshift galaxies \citep{riverathorsen24,berg26,rusakov26}. More generally, the ages, metallicities, star-formation histories, and stellar masses inferred for high-redshift galaxies heavily rely on stellar-population synthesis techniques largely developed for the nearby Universe \citep{tacchella23,looser24,curti24,curti25}. As demonstrated here, however, even highly star forming regions in nearby galaxies remain challenging for current techniques and models. Conditions in the early Universe ($\mathrm{z}\gtrsim2$) are likely to be even more extreme, and on top of that, star formation commonly occurs at substantially lower metallicities, where both the empirical and theoretical ingredients of SSP models become increasingly uncertain \citep{vazdekis10,chisholm19}. In particular, all SSP models in Appendix \ref{appendix:models} that self-consistently include very young ages ($<6\,\mathrm{Myr}$) and WR stars, fail to reproduce the observed WR features in the nuclear rings highlighting the need for improved stellar population synthesis models at ages of a few Myr \citep[see also][]{lopezsanchez10}. However, the small number statistics of high-mass stars make the inclusion of WR stars into SSP models highly stochastic \citep[see e.g.][for recent developments]{nacho26b}. On top of that, the onset and duration of the WR phase is dependent on other factors such as rotation and binarity \citep[e.g.][]{eldrige09,xiao18}, which are rarely taken into account \citep{bpass,posydon}. Thus, the development of such models is a non trivial task. \par
With our updated FSF routine we can study and quantify the physical properties of WR stars, that have led us to develop said update in the first place. In particular, the ratio of different types of WR stars, i.e. nitrogen-rich and carbon-rich ones, as well as early and late sub-types, strongly varies with metallicity and thus by extension also galaxy stellar mass. Generally, the WC/WN and late to early sub-type ratio increases with increasing metallicity \citep{crowther04,fernandes04,hadfield05,hadfield07,crowther06,crowther07, lopezsanchez10} due to the dependence of line-driven mass loss on metallicity \citep{abbott82,maeder91}. As a consequence, the star's outer envelope is stripped more easily, which allows for a more efficient exposure of the carbon-rich layer. In single stellar evolution, this also decreases the initial mass of the star needed to enter the WR phase, which in return increases the ratio of WR to O stars with increasing metallicity \citep{maeder94}. Therefore, measuring these ratios in integrated spectra for many different environments, locally and globally across the nearby galaxy population, \citep[e.g.][]{gomezgonzalez20,gomez21} could enable us to find more constraints on the WR phase and further develop stellar population models. \par
Our ad-hoc solution to include WR and OB star templates to the full spectral fitting approach makes exactly such measurements possible. Even though we have not yet fully quantified the robustness of the derived WC/WN ratios, it is evident from Figure \ref{fig:wcwn} that the results seem to be within reasonable ranges. Generally, some regions of elevated C\,{\sc iii}\,$\lambda$5696 emission show WC/WN ratios close to one, which is expected for high metallicity environments. Interestingly, region~3 in NGC\,5236 shows the lowest WC/WN ratio, followed by region~1. Region~2 on the other hand has a WC/WN ratio close to one. This result follows our observation from before, where region~3 has the most prominent N\,{\sc iii}\,$\lambda\lambda$4634,\,4641\/,42 emission in the blue bump followed by region~1, whereas it is practically absent in region~2 (see e.g. Figure \ref{fig:wrob}). Thus, this puts some confidence in the ability of our method to derive WC/WN ratios. Even more interesting perhaps, is that the WC/WN  ratios shown in Figure \ref{fig:wcwn} are based on the results from the nominal wavelength MUSE data, which in fact does not cover the blue bump. Somehow though the fitting procedure seems to be sensitive to WN stars to some degree. \par
Furthermore, pPXF naturally prefers late-type WC and WN templates over early-types, which is also in agreement with expectations in metal-rich environments. We have checked this explicitly by calculating the total luminosities in each Voronoi bin produced by WCL, WCE, WNL and WNE stars. We also note in this case that the distribution of different types of WR stars is remarkably similar between the nominal and extended wavelength data for NGC\,5236. Thus, our updated full spectral fitting method will potentially enable the measurement of WC/WN (and WR/O) across the full metallicity range. We leave this and the proper quantification of robustness and error estimation for future work. \par
Lastly, it is worth mentioning that, to our knowledge, the literature about the WR population in these galaxies is actually quite sparse. It is only well-established for NGC\,5236 to host a dominant WCL star population \citep{hadfield05,dellabruna22}. Interestingly, \citet{bresolin02} report the presence of WNL stars in our region~3, which is in agreement with our result, however they did not detect C\,{\sc iii}\,$\lambda$5696 emission. For NGC\,1365, \citet{phillips92} were the first to actually detect WC9 (latest sub-type) stars outside of the MW. Their region corresponds to the most northern WR region in our Figure \ref{fig:hst}. They estimated the number of WC9 stars in this region to be between $350-1400$. With our method we measure roughly 1800 WCL (PoWR WC templates with $\log\mathrm{T}_{\mathrm{eff}}<4.9$) stars in this region, which reassuringly lies in the same order of magnitude. In case of NGC\,3351, we found only one study by \citet{pindao02} that reports two candidate regions with C\,{\sc iii}\,$\lambda$5696 emission. In case of NGC\,1097, we could not find any literature reports on WR stars. This only highlights the immense sensitivity and capability of the MUSE instrument for such studies.

%%%%%%%%%%%%%%%%%%%%%%%%%%%%%%%%%%%%%%%%%%%%%%%%%%%%%%%%%%%%%%
\section{Conclusions and Summary}\label{sec:sum}

In this work, we detected broad C\,{\sc iii}\,$\lambda$5696 emission in NGC\,1097, NGC\,1365, NGC\,3351 and NGC\,5236, unveiling that each galaxy hosts a prominent population of late-type carbon-rich Wolf-Rayet (WCL) stars along their nuclear rings, which was previously largely unknown. Furthermore, we also report, for the first time, the discovery of several DIBs at 5789, 5797, 6283 and 6613\,\AA\ in the center of these galaxies (Figure \ref{fig:hst}). \par
These detections act as an independent empirical constraint on the physical conditions in these systems and resolve the puzzling properties of stellar populations in locally confined, high star forming regions along the nuclear ring of these galaxies previously reported in recent IFU surveys with MUSE (\citealp[TIMER:][]{Bittner20}; \citealp[PHANGS:][]{emsellem22,Pessa23}). The measured ages of these regions were young ($\lesssim 100\,\mathrm{Myr}$), but very metal-poor ($\lesssim-1\,\mathrm{dex}$) and largely extinction-free, which was in conflict with our understanding of chemical enrichment in galaxies. \par
We find that the occurrence of the WR stars coincides exactly with regions where the previously reported metallicities of the stellar populations are very low. Since WCL stars only appear in metal-rich environments, the low metallicities can immediately be ruled out and are thus an artifact, caused by the empirical EMILES \citep{emiles} single stellar population (SSP) models not including WR stars, as they were generally not constructed for very young stellar populations in mind. Furthermore, as DIBs appear along reddened sightlines, the overlap of the DIBs with some of the WR regions indicates the presence of some dust column. This also largely excludes the previously reported $\mathrm{E(B-V)}_{\star}=0$ values by \citet{emsellem22}. \par
The discovery of WR and DIB features in the MUSE data has led us to the development of an updated full spectral fitting (FSF) routine, that improves the recovery of ages, metallicities and stellar reddening in the star forming rings of these galaxies. We summarize our findings in the following:
\begin{itemize}
    \item The inclusion of WR and OB stars templates from the PoWR group \citep{hamann04,sander12,todt15,hainich19} to the EMILES SSP models in the WR regions eliminates the previously reported, very low metallicties. The models accurately recover the spectral features of the blue and red bump, which are sensitive to WN and WC stars respectively. Generally, the improvement is more significant for the extended wavelength data, as it also covers the blue bump. (Figures \ref{fig:wrob} \& \ref{fig:mets})
    \item The ages estimated from the OB templates are consistent with ages when the appearance of the WR phase is expected ($\sim 3\,\mathrm{Myr}$). Thus, they are able to provide reasonable age estimates in regions that  are younger than the age coverage of the EMILES+superyoung models. (Figure \ref{fig:ages})
    \item Being unaware of the presence of DIBs in the integrated spectrum leads to biases in the recovered metallicities towards more metal-poor values. Masking wavelength regions of prominent DIB absorption is generally safer, whereas modeling the DIB absorption during the FSF process can alleviate metal-poor values altogether in the case of the MUSE data with extended wavelength coverage. (Figure \ref{fig:dibs})
    \item Our new reddening maps derived from the stellar continuum do not show any unphysically low color excess values in regions of WR stars. Their structures follow more closely the one traced by the presence of DIBs (Figures \ref{fig:red2} \& \ref{fig:reds})
\end{itemize}
Furthermore, our updated FSF method produces age-metallicity distributions across the MUSE FoV that are now consistent with chemical enrichment and mixing time scales in nuclear star forming rings. with (Figure \ref{fig:agemet}). Moreover, metallicity maps divided by young and old stellar populations are now mostly spatially coherent (Figure \ref{fig:yo}). Still, in some areas, either in specific regions of prominent presence of WR stars or along the star forming ring and dust lanes, we see lower stellar metallicities than the surrounding regions, but to a much lesser degree than before. However, to either confirm or rule out the significance of dilution by metal-poor gas, we need to further improve our method by including nebular line and continuum emission as well as test the influence of dust. \par
Lastly, we demonstrate that due to the power of MUSE, we are able to measure spatially resolved maps of DIBs and different WR sub-types for the nearby galaxy population. This opens up two new eras: 1) understanding the origin of DIBs by complementing these results with other properties of the ISM with ample auxillary data and 2) connecting the high-mass end of star formation as traced by WR stars to feedback processes and aiding the development of new stellar population models necessary to understand galaxy formation in nearby Universe and at high redshifts.

%%%%%%%%%%%%%%%%%%%%%%%%%%%%%%%%%%%%%%%%%%%%%%%%%%%%%%%%%%%%%%
\begin{acknowledgements}
      AB thanks the TIMER collaboration for discussions and feedback after presenting the results of this work for the first time. AB also thanks Eric Emsellem for fruitful discussions and pointing out the inconsistencies in the kinematic maps from PHANGS and an earlier version of this paper. JF-B and IM-N acknowledge support from the PID2022-140869NB-I00 grant from the Spanish Ministry of Science and Innovation. Based on observations collected at the European Southern Observatory under ESO programmes [Program IDs: 097.B-060(A), 096.B-0057(A)] and data obtained from the ESO Science Archive Facility with DOI under \url{https://doi.org/10.18727/archive/42}. Computations for this work were performed on the HPC system Vera at the Max Planck Computing and Data Facility. This research made use of the Python packages \texttt{NumPy} \citep{harris2020}, \texttt{SciPy} \citep{virtanen2020}, \texttt{Astropy}\citep{astropy2013,astropy2018,astropy2022}, \texttt{SpectRes} \citep{carnall2017} and \texttt{multicolorfits} \citep{cigan2019}. The figures presented in this work were created using \texttt{Matplotlib} \citep{hunter2007} and the colourmaps provided by \texttt{cmocean} \citep{thyng2016} and Scientific Colour Maps \citep{crameri2018,crameri2020}.
\end{acknowledgements}

% Please note that we have included the references below in
% order to compile the document, but we ask you to:

\bibliographystyle{aa.bst}
\bibliography{wr.bib}

%%%%%%%%%%%%%%%%%%%%%%%%%%%%%%%%%%%%%%%%%%%%%%%%%%%%%%%%%%%%%%%
% Appendices must be placed after   \end{thebibliography}
% They will be placed automatically on a new page.
%%%%%%%%%%%%%%%%%%%%%%%%%%%%%%%%%%%%%%%%%%%%%%%%%%%%%%%%%%%%%%%
\begin{appendix}

\section{Fits with SSP Models with build-in WR stars still fail}\label{appendix:models}

\begin{figure}
\centering
\includegraphics[width=0.95\columnwidth]{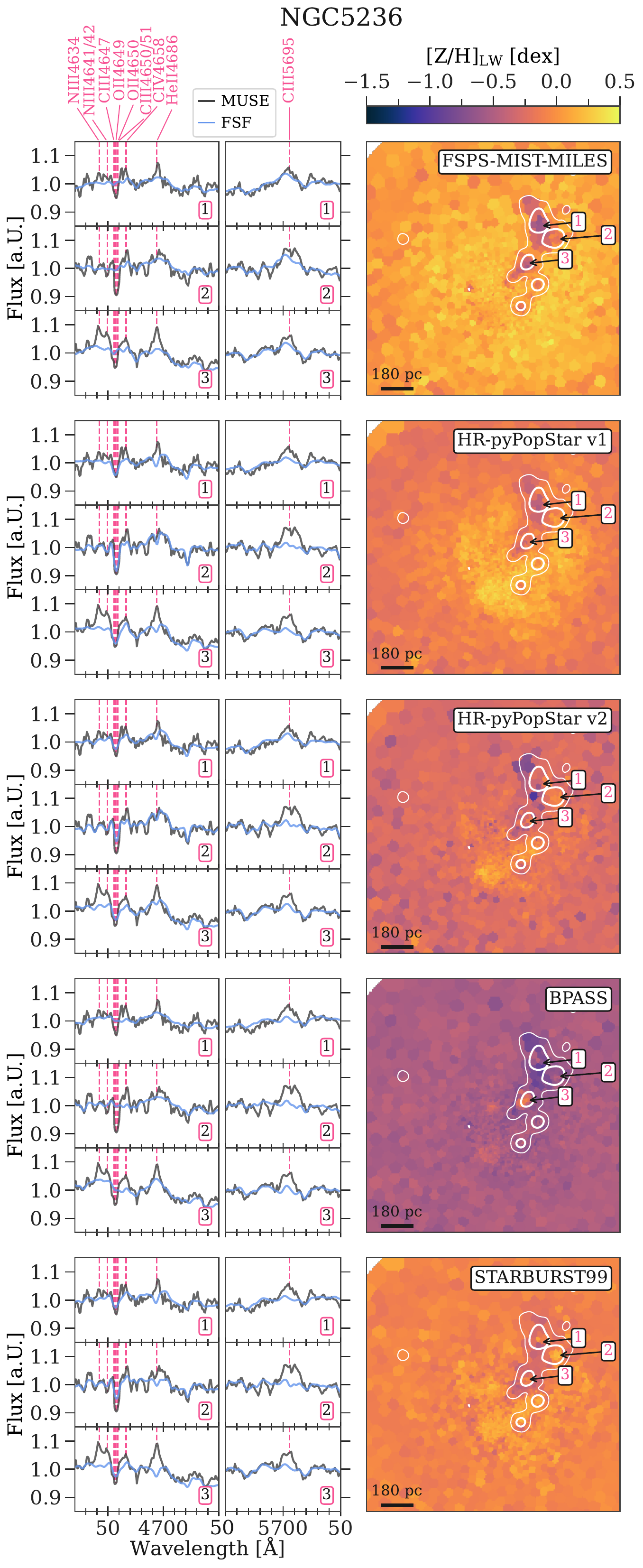}
\caption{\textit{Top to bottom}: Full spectral fitting (FSF) results for the extended wavelength MUSE data of NGC\,5236 using five different SSPs models that include very young ages ($\ll 10\,\mathrm{Myr}$) and WR features. \textit{Left column}: Zoom-ins to the blue and red bump of the three regions marked in Figure \ref{fig:hst} (observed spectra: \textit{dark gray}, FSF fit: \textit{blue}). \textit{Right column}: The resulting light-weighted mean metallicity maps. None of the models are able to produce the blue and red bump features well simultaneously.}
\label{fig:ssps}
\end{figure}

In Figure \ref{fig:ssps} we show light-weighted metallicity maps recovered from the extended MUSE data of NGC\,5236 with five different models that all include very young ages ($\ll 10\,\mathrm{Myr}$) and WR models during the construction of the SSPs. The models are the following: \par
\textbf{FSPS-MIST-MILES}: These models follow the ones used by \citet{sextl23,sextl26}. They were constructed with the \texttt{FSPS} code \citep{conroy09,conroy10} using MILES stellar spectra \citep{sanchezblazquez06}, MIST isochrones \citep{choi16} and a \citet{chabrier} IMF. Stellar spectra of additional evolutionary phases not sampled by the MILES library are included during the construction of the SSPs. These are: post-AGB \citep{rauch03}, WR \citep{smith02}, O-rich TP-AGB \citep{lancon02}, C-rich TP-AGB \citep{aringer09} and hot ($\mathrm{T}_{\mathrm{eff}}>25.000\,\mathrm{K}$) MS \citep[][section 2.3.2]{bpass} stars. The grid spans 52 ages from $0.1\,\mathrm{Myr}$ until $12.5\,\mathrm{Gyr}$ \citep[see][Figure 2 for the exact values]{sextl23} and 10 metallicities from $-1.75\,\mathrm{dex}$ until $0.5\,\mathrm{dex}$. \par
\textbf{HR-pyPopStar v1}: The library by \citet{pypop1} is fully based on theoretical stellar spectra. The main library consists of models by \citet{coelho14} with WR and OB stars from the PoWR team \citep{hamann04,sander12,todt15,hainich19} and Post-AGB/PN models by \citep{rauch03}. The isochrones are from the PADOVA group and described in \citep{popstar}. We again choose a \citep{chabrier} IMF. In total, we use 103 ages from $0.1\,\mathrm{Myr}$ until $13.5\,\mathrm{Gyr}$ and the four metallicities from $\mathrm{Z}=0.004$ until $0.05$. \par
\textbf{HR-pyPopStar v2}: This library by \citet{pypop2} mainly updates the previous one by adding two metallicities at $\mathrm{Z}=0.0001$ and $0.0004$ and replacing the \citet{coelho14} spectra with models from \citet{munari05} and \citet{husser13}. \par
\textbf{BPASS}: We use BPASS models version 2.2.1 \citep{bpass,bpass2} with a \citet{chabrier} IMF and an upper mass cutoff of $100\,{\mathrm{M}_{\star}}$. We select the binary evolution models to test their influence on the WR features. These models include the BASEL library \citep{westera02} and spectra from \citet{conroy14} as a base, with WR stars from the PoWR team \citep{hamann04,sander12,todt15} and white dwarfs from \citet{levenhagen17}. The grid we select spans 42 ages $1\,\mathrm{Myr}$ until $12.5\,\mathrm{Gyr}$ and 11 metallicities from $\mathrm{Z}=0.001$ to $\mathrm{Z}=0.04$. \par
\textbf{STARBURST99}: We run the \texttt{STARBURST99} code \citep{starburst99} with the high-resolution optical spectra from \citet{martins05} and the GENEVA isochrones with high mass-loss rates \citep[][and references therein]{meynet94}. It also uses WR models from \citet{smith02} and cool atmospheres from \citet{lejeune97}. As the \citet{chabrier} IMF is not available within the code, we used the one from \citet{kroupa}. All other parameters are kept to their default values. The age grid spans from $0.1\,\mathrm{Myr}$ until $1\,\mathrm{Gyr}$ in $0.05\,\mathrm{dex}$ steps and from $1\,\mathrm{Gyr}$  until $13\,\mathrm{Gyr}$ in $0.01\,\mathrm{dex}$ steps resulting in 169 values spans. The metallicity grid has four values from $\mathrm{Z}=0.001$ to $\mathrm{Z}=0.04$. \par
We apply our updated full spectral fitting routine described in section \ref{sec:update}\footnote{We note that these results do not change significantly with the ``PHANGS-DAP''-like pPXF procedure described in section \ref{sec:dap}.} with these five SSP libraries instead of the EMILES-BASTI-superyoung+WR+OB combination. The DIBs were masked in this process, just like in section \ref{sec:wr}. \par
Even though the WR regions do not appear with such a stark contrast of very low metallicities for these five models compared to the rest of the galaxy as the EMILES models, they are still $0.25-1\,\mathrm{dex}$ more metal-poor compared to the surroundings. The metallicity maps recovered with the BPASS and the HR-pyPopStar v2 models are noticeably more metal-poor, with mean values across the map of $-0.2\,\mathrm{dex}$ and $-0.5\,\mathrm{dex}$ respectively, whereas the other models produce mean values around solar. Considering statistical uncertainties of perhaps $0.1\,\mathrm{dex}$, the BPASS metallicity map in particular is inconsistent with expectations of the center of NGC\,5236 from independent tracers \citep[e.g.][]{hernandez21}. \par
Lastly, none of the models can reproduce the spectral features in the red and blue bump well at the same time. Only the FSPS-MIST-MILES models fit the C\,{\sc iii}\,$\lambda$5696 line well, but completely miss the C\,{\sc iii}/O\,{\sc ii} absorption complex. The HR-pyPopStar v1, on the other hand, fit that feature the best, while v2 and STARBURST99 also provide decent fits to that particular absorption complex. All libraries struggle to model the N\,{\sc iii} and He\,{\sc ii} emission lines in the blue bump.

\section{MW vs. LMC metallicity WR+OB templates}\label{appendix:lmc}

\begin{figure*}
\centering
\includegraphics[width=\textwidth]{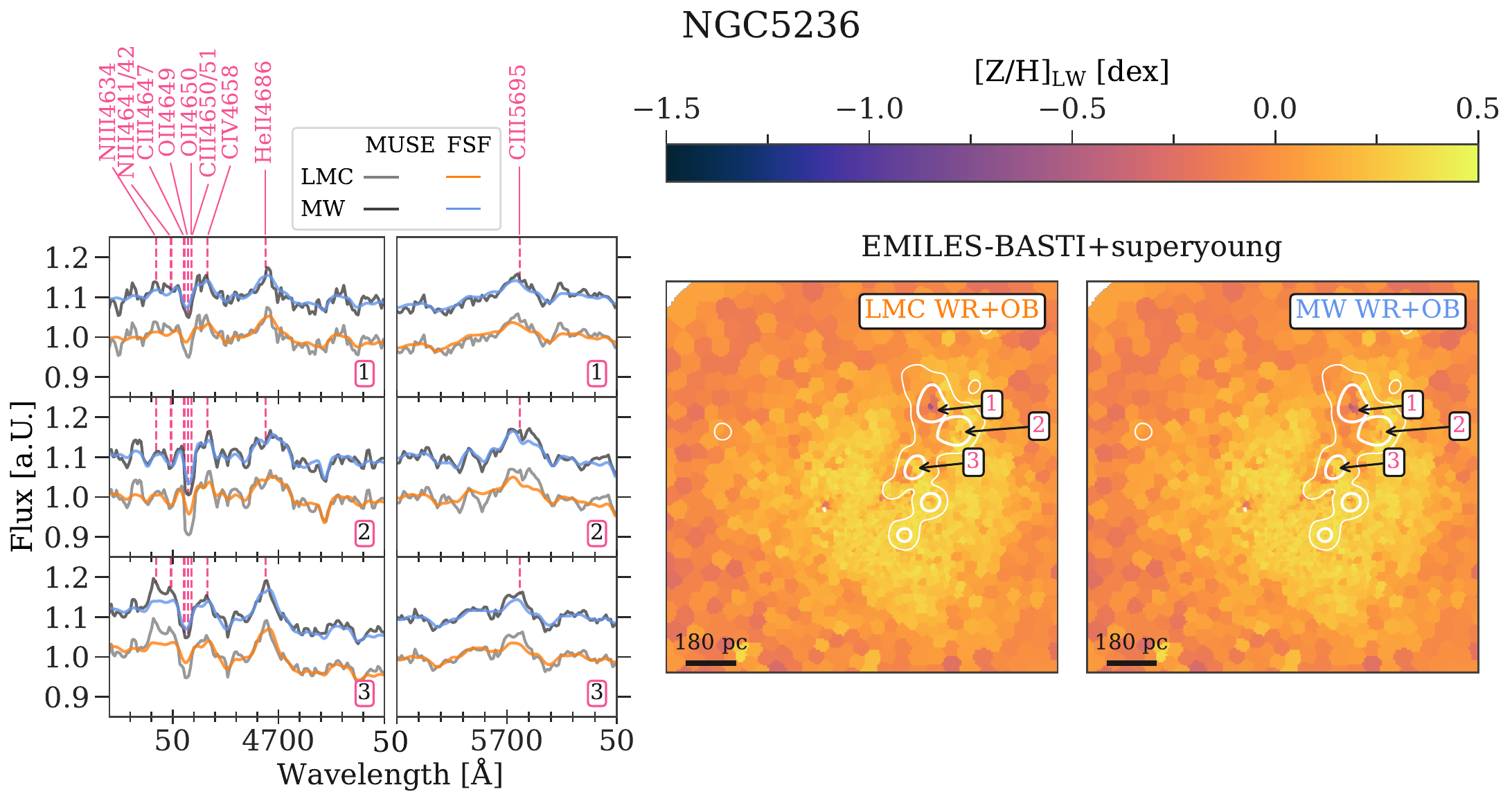}
\caption{Comparison between using WR and OB star templates from PoWR with MW (solar; \textit{blue}) and LMC (half solar; \textit{orange}) metallicity in the full spectral fitting (FSF) procedure. \textit{Left column}: Zoom-ins to the blue and red bump of the three regions marked in Figure \ref{fig:hst} (observed spectra: \textit{dark \& light gray}, FSF fit: \textit{blue \& orange}). \textit{Right column}: The resulting light-weighted mean metallicity maps. The solar metallicity WR and OB templates clearly result in a better spectral fit to the blue and red bump region, even though the resulting metallicity maps is very similar for both MW and LMC metallicity templates.}
\label{fig:lmc}
\end{figure*}

In Figure \ref{fig:lmc} we show the comparison between using MW (solar) and LMC (half solar) metallicity for the WR and OB PoWR stellar templates in our updated fitting routine from section \ref{sec:update}. Whereas the recovered light-weighted metallicity map of the extended wavelength data of NGC\,5236 is more or less equal for both (perhaps a tiny amount of lower metallicity values are apparent in region~1 for the LMC templates), we see that the C\,{\sc iii}\,$\lambda$5696 line and the C\,{\sc iii}/O\,{\sc ii} absorption complex are better fit with the MW metallicity models, justifying their use.

\section{Updated FSF routine with full EMILES SSP grid}\label{appendix:amr}

\begin{figure*}
\centering
\includegraphics[width=\textwidth]{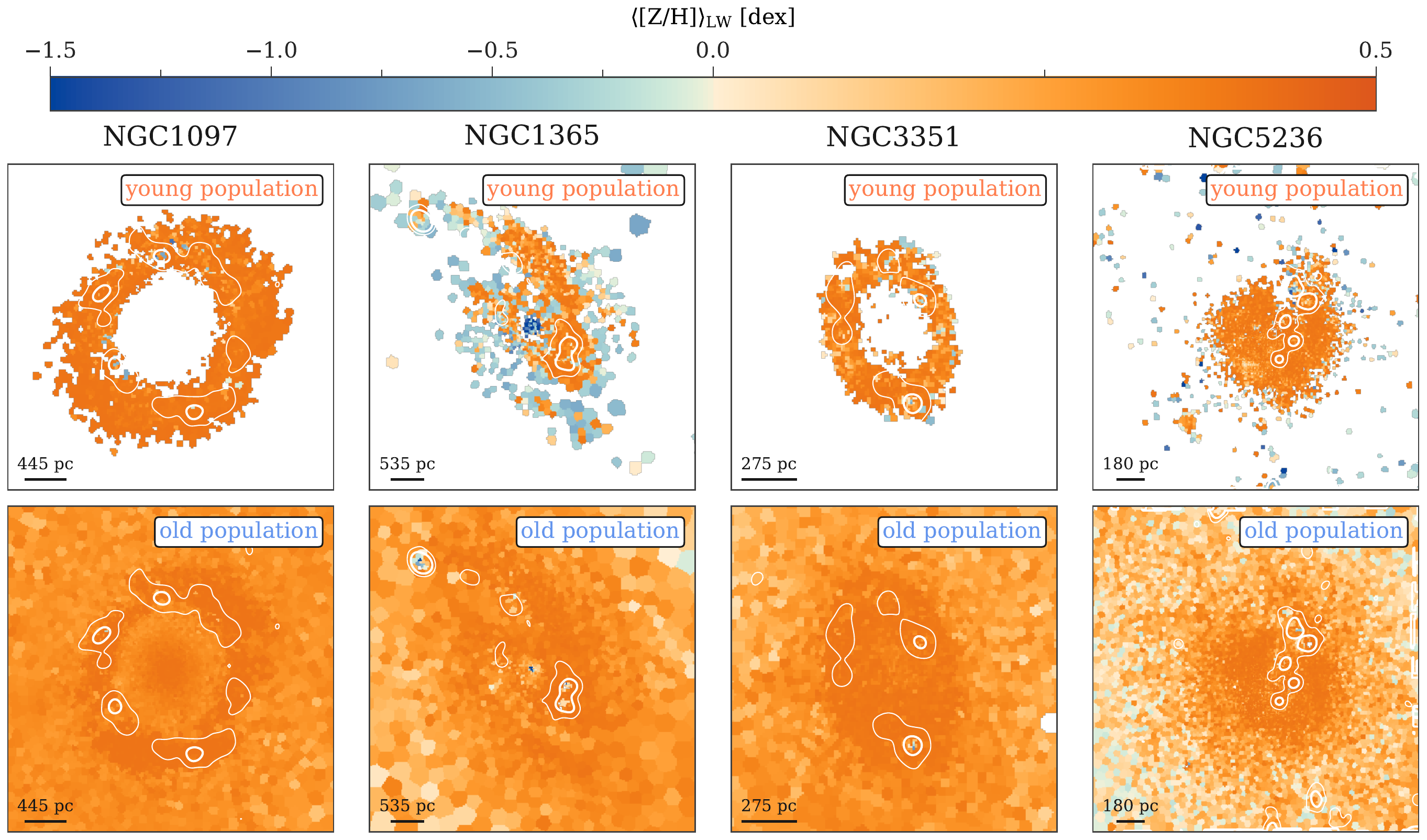}
\caption{Mass-weighted linear stellar metallicity maps for the young ($<300\,\mathrm{Myr}$; \textit{top row}) and old ($\geq300\,\mathrm{Myr}$; \textit{bottom row}) population recovered with our updated full spectral fitting routine for NGC\,1097, NGC\,1365, NGC\,3351 and NGC\,5236 (\textit{left to right}) using the full grid of available ages and metallicities of the EMILES SSP models. The white contours mark the equivalent widths at $0.2\,$\AA\ (\text{thin lines}) and $0.6\,$\AA\ (\text{thick lines}) for C\,{\sc iii}\,$\lambda$5696 from Figure \ref{fig:hst}. Except for NGC\,1365, the young populations have metallicities above solar. The metallicity map for NGC\,1365 is now more metal-rich for the young and old population respectively as compared to Figure \ref{fig:yo}.}
\label{fig:yo2}
\end{figure*}

We test here the age and metallicity recovery with our updated pPXF routine using the full EMILES SSP age-metallicity grid (708 models) instead of the reduced one used by \citet[][112 models]{emsellem22}. This includes SSP models with metallicities down to $\sim-2.3\,\mathrm{dex}$, which are regarded as ``unsafe'' \citep[see]{vazdekis10}. In short, expanding to the full metallicity grid does not reintroduce very metal-poor values in the WR regions with our updated pPXF routine. In particular, the metal-poor regions for the young population ($<300\,\mathrm{Myr}$) in NGC\,1365 from \ref{fig:yo} are greatly reduced with the full EMILES SSP grid as seen in Figure \ref{fig:yo2}. The mass-weighted linear metallicity map for the old population ($\geq300\,\mathrm{Myr}$) is also overall more metal-rich for the full grid compared to the restricted one. \par
\begin{figure*}
\centering
\includegraphics[width=\textwidth]{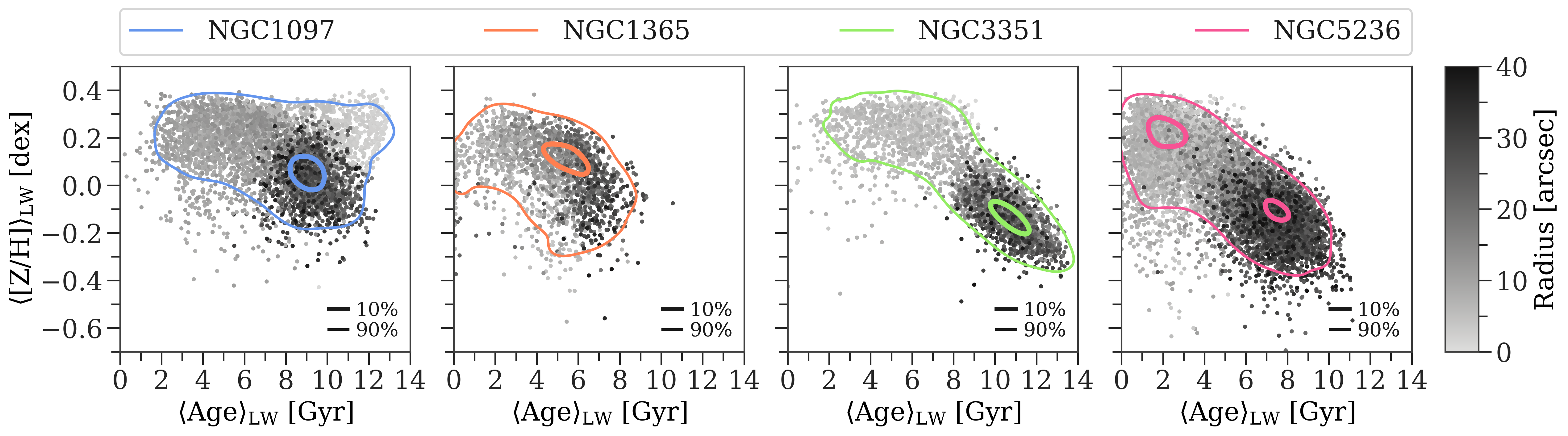}
\caption{Age-metallicity distribution for individual Voronoi bins over the whole MUSE field-of-view for NGC\,1097, NGC\,1365, NGC\,3351 and NGC\,5236 (\textit{left to right}) recovered with our updated full spectral fitting routine and the full age-metallicity grid of the EMILES SSP models. The points are color-coded according to the distance from the galaxy center. We also show contours encompassing $10\%$ and $90\%$ of all points. Points within the central $3^{\prime\prime}$ of NGC\,1365 are not shown due to AGN contamination. The spread of metallicities is clearly larger than for Figure \ref{fig:agemet}, but points also are not running into the grid boundaries for NGC\,1097 and NGC\,3351.}
\label{fig:agemet3}
\end{figure*}

When looking at the resulting age-metallicity distributions using the full range of available EMILES SSP models in Figure \ref{fig:agemet3}, we notice two main changes. First, the inferred mean ages and metallicities in the central region of NGC\,1097 and the outskirts of NGC\,3351 no longer exhibit saturation at the limits of the adopted age-metallicity grid. Second, even though the spread in the metallicity direction is slightly higher, the overall shape of the age-metallicity distribution does not change. We acknowledge that there is an increase of Voronoi bins with metallicities that now scatter below the overall distribution. However, this is expected when allowing for lower metallicities and is nowhere close to the extreme values with the old pPXF routine (without WR and OB templates) using only a subset of the EMILES SSP models. Thus, we conclude that our updated pPXF method is largely robust against including low metallicity ($<-1.5\,\mathrm{dex}$) SSP templates.

\end{appendix}
\end{document}